\documentclass[prd,nopacs,preprintnumbers,twocolumn,amsmath,nofootinbib,amssymb]{revtex4}
\usepackage{rotating}
\usepackage{natbib}
\usepackage{longtable,pdflscape}
\usepackage{graphicx,color,dcolumn,booktabs,bm}
\usepackage{epsfig,dsfont,amssymb,amsmath,amsfonts,amsbsy,mathrsfs}
\usepackage{feynmf}   
\usepackage{slashed}  
\usepackage{cases}
\usepackage{xcolor}
\usepackage{float}
\usepackage{makecell}
\usepackage{multirow}
\usepackage{array}
\usepackage{gensymb}
\usepackage{txfonts}
\usepackage{overpic}
\usepackage{epstopdf}
\usepackage{indentfirst}
\usepackage{threeparttable}
\usepackage{upgreek}



\usepackage[margin=1in,letterpaper]{geometry} 

\graphicspath{{Figures/}} %

\usepackage{hyperref}
\hypersetup{colorlinks,citecolor=blue,anchorcolor=red,menucolor=red, linkcolor=red,filecolor=red,runcolor=red,urlcolor=blue,frenchlinks=red}

\makeatletter
\@addtoreset{equation}{section}
\makeatother
\renewcommand{\theequation}{\arabic{section}.\arabic{equation}}
\allowdisplaybreaks

\newcolumntype{I}{!{\vrule width 0.9pt}}

\begin{document}

\title{Exploring the weak decay dynamics of bottom-charmed baryons: Nonleptonic decays into double-charmed baryons}
\author{Yu-Shuai Li$^{1}$}\email[Corresponding author: ]{liysh@upc.edu.cn}
\affiliation{$^1$ College of Science, China University of Petroleum, Qingdao, Shandong 266580, China}

\begin{abstract}
In this paper, we investigate five two-body nonleptonic decays of bottom-charmed baryons induced by the tree-level $b\to{c\bar{u}d}$ weak transition, \textit{i.e.,} $\Xi_{bc}^{+}\to\Xi_{cc}^{++}\pi^{-}$, $\Xi_{bc}^{+}\to\Xi_{cc}^{+}\pi^{0}$, $\Xi_{bc}^{0}\to\Xi_{cc}^{+}\pi^{-}$, $\Omega_{bc}^{0}\to\Omega_{cc}^{+}\pi^{-}$, and $\Omega_{bc}^{0}\to\Xi_{cc}^{+}K^{-}$ processes. Both the $W$-emission and $W$-exchange contributions are evaluated within the nonrelativistic quark model using dynamically determined baryon wave functions obtained by numerically solving the corresponding three-body Schr\"{o}dinger equations with a nonrelativistic potential model. Our results show that the three channels dominated by the external $W$-emission ($T$) diagrams have large branching fractions, with $\mathcal{B}(\Xi_{bc}^{+}\to\Xi_{cc}^{++}\pi^{-})=7.21\times10^{-4}$, $\mathcal{B}(\Xi_{bc}^{0}\to\Xi_{cc}^{+}\pi^{-})=1.85\times10^{-4}$, and $\mathcal{B}(\Omega_{bc}^{0}\to\Omega_{cc}^{+}\pi^{-})=4.74\times10^{-4}$. Moreover, although the $W$-exchange amplitudes are much smaller than those contributed by the $T$ diagrams, they are comparable in magnitude to the inner $W$-emission ($C^{\prime}$) amplitudes. The interference between the $W$-emission and $W$-exchange amplitudes can therefore significantly modify the total branching fractions, particularly for the channel $\Xi_{bc}^{+}\to\Xi_{cc}^{+}\pi^{0}$. Finally, based on the experimentally observed decay modes of the double-charmed baryons, we also discuss possible reconstruction chains for the predicted nonleptonic decays, providing useful guidance for future experimental searches for bottom-charmed baryons.
\end{abstract}

\maketitle

\section{Introduction}
\label{sec1}

As predicted by the constituent quark model, a bottom quark and a charm quark can combine with a light quark ($u$, $d$, or $s$) to form bottom-charmed baryons, namely $\Xi_{bc}^{+}(bcu)$, $\Xi_{bc}^{0}(bcd)$, and $\Omega_{bc}^{0}(bcs)$. The mass spectra of the $\Xi_{bc}^{+,0}$ and $\Omega_{bc}^{0}$ baryons have been extensively investigated in Refs.~\cite{Ebert:2002ig,Shah:2016vmd,Shah:2017liu,Li:2019ekr,Salehi:2019kvb,Li:2021bkj,Yin:2021uom,Oudichhya:2022ssc,Ghalenovi:2022dok,Kakadiya:2022abt,Song:2023cyk,ShekariTousi:2024mso,Pan:2025lmd,Li:2025ugt,ShekariTousi:2025xox,Chen:2026wxd,Pandey:2026crq}, and the ground states are generally expected to have masses in the range of $6.8-7.1~\text{GeV}$~\cite{Ebert:2002ig,Karliner:2014gca,Brown:2014ena,Shah:2017liu,Weng:2018mmf,Li:2019ekr,Shi:2019hbf,Zhang:2021yul,Yin:2021uom,Li:2021bkj,Oudichhya:2022ssc,Kakadiya:2022abt,Ghalenovi:2022dok,Abu-shady:2022nli,He:2023gqh,Song:2023cyk,Li:2025ugt,Chen:2026wxd,Yu:2026jis}. The study of bottom-charmed baryons provides a unique environment for investigating the interplay between heavy- and light-quark degrees of freedom, and exploring the nonperturbative dynamics of QCD.

The nonleptonic decay properties of bottom-charmed baryons have attracted considerable interest, and have been investigated in various theoretical approaches. These studies have covered both $b$ quark-induced and $c$ quark-induced decays. In Ref.~\cite{Luchinsky:2020fdf}, the authors analyzed the exclusive nonleptonic decays of the $\Xi_{bc}^{+}$ into the double-charmed baryon $\Xi_{cc}^{++}$ accompanied by light meson production, $\Xi_{bc}^{+}\to\Xi_{cc}^{++}\mathcal{R}$ with $\mathcal{R}$ denoting $2\pi$, $3\pi$, $4\pi$, or $5\pi$, using the factorization model. The branching fraction of purely $W$-exchange process $\Xi_{bc}^{0}\to{pK^{-}}$ induced by $bc{\to}us$ transition was evaluated using the perturbative QCD approach, and was expected to be of the order of $10^{-7}-10^{-8}$~\cite{Li:2017ndo}. The inclusive decay $\mathcal{B}_{bc}\to\mathcal{B}_{cc}+X$ was evaluated within the nonrelativistic potential quark model~\cite{Yang:2026dfm}. The decay rates for four dominant channels, \textit{i.e.,} $X=\bar{c}s$, $\bar{u}s$, $e/\mu\bar{\nu}$, and $\tau\bar{\nu}_{\tau}$, were computed, and a total inclusive decay width was estimated to be $\Gamma(\mathcal{B}_{bc}\to\mathcal{B}_{cc}+X)\approx4.1\times10^{-13}~\text{GeV}$. The inclusive weak decay $\Xi_{bc}\to\mathcal{B}_{cc}+X$ was studied in Ref.~\cite{Ahmed:2026dlo}, with the hyperfine mixing effects taken into account. The exclusive nonleptonic decays involving both $1/2\to1/2$~\cite{Wang:2017mqp} and $1/2\to3/2$~\cite{Zhao:2018mrg} baryon transitions have been systematically investigated within the light-front quark model, considering only the external $W$-emission contributions. In addition, the effects of hadronic final-state interactions (FSIs) have been taken into account to systematically study the nonleptonic decays $\mathcal{B}_{bc}\to\mathcal{B}_{b}P$~\cite{Han:2021gkl} and $\mathcal{B}_{bc}\to\mathcal{B}_{b}V$~\cite{Jia:2026qbi}, with $P$ and $V$ representing light pseudoscalar and vector mesons, respectively. The process $\Xi_{bc}^{+}\to{J/\psi}\Xi_{c}^{+}$ has also been evaluated by considering the FSI effects, and its branching fraction was predicted to be $(1.55^{+0.50}_{-0.42})\times10^{-4}$~\cite{Hu:2025pjg}. The irreducible-representation approach based on $\text{SU(3)}$ flavor symmetry has also been widely employed to establish relations among decay amplitudes of different channels~\cite{Wang:2017azm,Shi:2017dto,Zhang:2018llc,Pan:2020qqo}.

The experimental search for bottom-charmed baryons has been actively pursued by the LHCb Collaboration. In 2020, a search for the $\Xi_{bc}^{0}$ baryon was performed in the $D^{0}pK^{-}$ final state using $pp$ collision data collected by the LHCb experiment between 2016 and 2018 at a center-of-mass energy of $\sqrt{s}=13~\text{TeV}$~\cite{LHCb:2020iko}. No significant signal was found in the invariant mass range of $6.7-7.2~\text{GeV}$. Subsequently, the LHCb Collaboration extended the search to the $\Xi_{bc}^{0}$ and $\Omega_{bc}^{0}$ baryons via their decays to $\Lambda_{c}^{+}\pi^{-}$ and $\Xi_{c}^{+}\pi^{-}$ final states, respectively~\cite{LHCb:2021xba}. No significant signals were found for invariant masses between $6.7-7.3~\text{GeV}$. In 2022, the LHCb Collaboration reported the first search for $\Xi_{bc}^{+}$ decaying to $J/\psi\Xi_{c}^{+}$, using a data sample recorded at $\sqrt{s}=7$, $8$, and $13~\text{TeV}$~\cite{LHCb:2022fbu}. Although two most significant structures were observed at $6571$ and $6694~\text{MeV}$ with local significance of $4.3~\sigma$ and $4.1~\sigma$, their global significances were reduced to $2.8~\sigma$ and $2.4~\sigma$, respectively, indicating that the experimental identification of the $\Xi_{bc}^{+}$ remains inconclusive with the current data sample. To date, no bottom-charmed baryon has been firmly established experimentally, calling for further experimental searches with increased data samples and through additional decay modes, as well as continued theoretical studies.

The experimental observation of double-charmed baryons offers valuable references for experimental searches for bottom-charmed baryons. Earlier, in 2017, the LHCb Collaboration first observed the $\Xi_{cc}^{++}$ through its decay into $\Lambda_{c}^{+}K^{-}\pi^{+}\pi^{+}$~\cite{LHCb:2017iph}. Subsequently, several additional decay modes were established, including $\Xi_{cc}^{++}\to\Xi_{c}^{+}\pi^{+}$~\cite{LHCb:2018pcs}, $D^{+}pK^{-}\pi^{+}$~\cite{LHCb:2019ybf}, $\Xi_{c}^{\prime+}\pi^{+}$~\cite{LHCb:2022rpd}, and $\Xi_{c}^{0}\pi^{+}\pi^{+}$~\cite{LHCb:2025shu}. More recently, the LHCb Collaboration reported the observation of the single-charged double-charmed baryons $\Xi_{cc}^{+}$ and $\Omega_{cc}^{+}$ in the $\Lambda_{c}^{+}K^{-}\pi^{+}$~\cite{LHCb:2026pxn} and $\Omega_{c}^{0}\pi^{+}$~\cite{LHCb:2026lnj} final states, respectively. These developments provide experimentally established decay channels for reconstructing double-charmed baryons and motivate further investigations of bottom-charmed baryon decays into double-charmed baryons as potential discovery channels. In this work, we therefore focus on the nonleptonic decays of bottom-charmed baryons into a double-charmed baryon and a light pseudoscalar meson ($\pi$ or $K$), \textit{i.e.,} $\Xi_{bc}^{+}\to\Xi_{cc}^{++}\pi^{-}$, $\Xi_{bc}^{+}\to\Xi_{cc}^{+}\pi^{0}$, $\Xi_{bc}^{0}\to\Xi_{cc}^{+}\pi^{-}$, $\Omega_{bc}^{0}\to\Omega_{cc}^{+}\pi^{-}$, and $\Omega_{bc}^{0}\to\Xi_{cc}^{+}K^{-}$ processes.

The decay amplitudes of baryon nonleptonic decays receive contributions from both $W$-emission diagrams, including external $W$-emission, internal $W$-emission, and inner $W$-emission diagrams, and $W$-exchange diagrams~\cite{Cheng:2021qpd}. The external and internal $W$-emission diagrams are factorizable, and the corresponding decay amplitudes can often be evaluated as the product of baryon transition matrix element and meson decay constant under the naive factorization assumption. In contrast, nonfactorizable $W$-exchange diagrams are more challenging to evaluate. The pole model provides an effective phenomenological approach to deal with $W$-exchange diagrams, and has been widely applied to nonleptonic decays of charmed baryons~\cite{Cheng:1991sn,Cheng:1993gf,Sharma:2017txj,Cheng:2018hwl,Zou:2019kzq,
Cheng:2020wmk,Ivanov:2020iaq,Hu:2020nkg,Niu:2020gjw,Meng:2020euv,Niu:2021qcc,
Liu:2022igi,Zeng:2022egh,Cheng:2022kea,Cheng:2022jbr,Ivanov:2023wir,Liu:2023dvg,
Li:2025alu,Niu:2025lgt,Li:2025mxz,Li:2025noz,Li:2026kxp} and bottom baryons~\cite{Niu:2021qcc,Cheng:2022kea,Cheng:2022jbr}. In this approach, the decay amplitudes from $W$-exchange diagrams are constructed by considering intermediate baryon-pole states. The dominant contributions to the parity-conserving (PC) amplitudes generally come from intermediate $J^{P}=1/2^{+}$ ground-state baryon poles, while the parity-violating (PV) amplitudes are primarily associated with low-lying $J^{P}=1/2^{-}$ baryon resonances~\cite{Cheng:1991sn}.

This paper is organized as follows. In Sec.~\ref{sec2}, we present the relevant Feynman diagrams and then derive the corresponding $W$-emission and $W$-exchange amplitudes within the nonrelativistic quark model (NRQM), with the latter evaluated within the pole model. In Sec.~\ref{sec3}, we introduce the nonrelativistic quark potential and determine the baryons spectra and spatial wave functions by numerically solving the three-body Schr\"{o}dinger equations, employing the Gaussian expansion method. In Sec.~\ref{sec4}, we present the numerical results for the decay amplitudes, as well as branching fractions and asymmetry parameters, followed by a discussion of the prospects for experimental searches. Finally, a summary is given in Sec.~\ref{sec5}.

\section{Weak decay amplitudes in the nonrelativistic quark model}
\label{sec2}

\subsection{Feynman diagrams and effective weak Hamiltonian}
\label{sec2.1}

\begin{figure*}[htbp]\centering
  \includegraphics[width=0.9\textwidth]{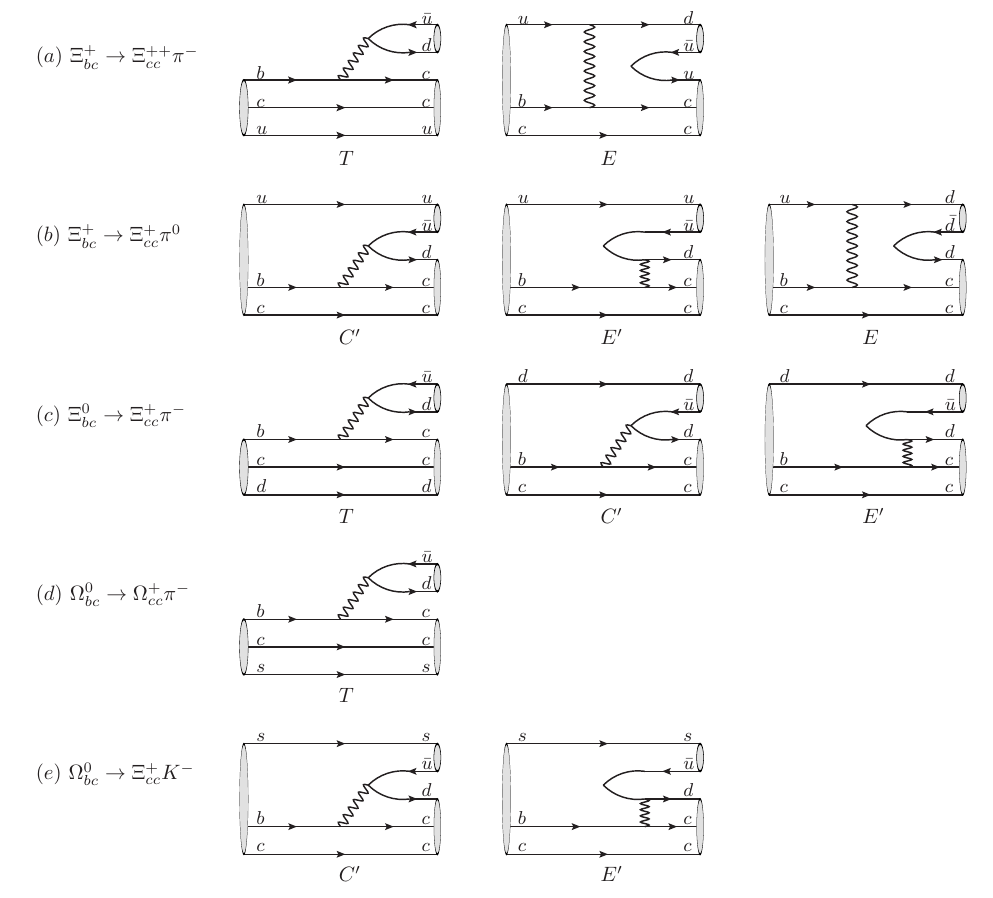}
  \caption{Feynman diagrams for the five two-body nonleptonic decays of bottom-charmed baryons considered in this work: (a) $\Xi_{bc}^{+}\to\Xi_{cc}^{++}\pi^{-}$, (b) $\Xi_{bc}^{+}\to\Xi_{cc}^{+}\pi^{0}$, (c) $\Xi_{bc}^{0}\to\Xi_{cc}^{+}\pi^{-}$, (d) $\Omega_{bc}^{0}\to\Omega_{cc}^{+}\pi^{-}$, and (e) $\Omega_{bc}^{0}\to\Xi_{cc}^{+}K^{-}$.}
  \label{fig:FeynmanDiagrams}
\end{figure*}

The quark-level Feynman diagrams for the five two-body nonleptonic decays considered in this work are shown in Fig.~\ref{fig:FeynmanDiagrams}. All these processes proceed through the tree-level weak transition $b\to{c\bar{u}d}$. As illustrated in Fig.~\ref{fig:FeynmanDiagrams}, the relevant decay amplitudes receive contributions from the external $W$-emission ($T$), the inner $W$-emission ($C^{\prime}$), and the $W$-exchange ($E$ and $E^{\prime}$) diagrams.

The effective weak Hamiltonian governing the considered nonleptonic decay is given by
\begin{equation}
\mathcal{H}_{\text{weak}}=\frac{G_{F}}{\sqrt{2}}V_{cb}V_{ud}^{*}\Big{[}c_{1}(\mu)\hat{\mathcal{O}}_{1}+c_{2}(\mu)\hat{\mathcal{O}}_{2}\Big{]},
\label{eq:Hamiltonian}
\end{equation}
where $G_{F}=1.16637\times10^{-5}~\text{GeV}^{-2}$ is the Fermi coupling constant, and $\vert{V_{cb}}\vert=40.7\times10^{-3}$ and $\vert{V_{ud}}\vert=0.97367$~\cite{ParticleDataGroup:2026mpi} are the Cabibbo-Kobayashi-Maskawa matrix elements. The four-fermion operators are defined as
\begin{equation}
\hat{\mathcal{O}}_{1}=(\bar{d}u)(\bar{c}b),~~~\hat{\mathcal{O}}_{2}=(\bar{c}u)(\bar{d}b),
\end{equation}
respectively, with $(\bar{q}_{1}q_{2})\equiv\bar{q}_{1}\gamma_{\mu}(1-\gamma_{5})q_{2}$. $c_{1,2}$ are the corresponding Wilson coefficients. In our numerical calculations, we adopt $c_{1}(\mu)=1.078$ and $c_{2}(\mu)=-0.185$ at the renormalization scale $\mu=4.4~\text{GeV}$~\cite{Cheng:2026siq}. 

Using the effective Hamiltonian in Eq.~\eqref{eq:Hamiltonian}, and the concrete Feynman diagrams shown in Fig.~\ref{fig:FeynmanDiagrams}, we evaluate the $W$-emission and $W$-exchange amplitudes for $\Xi_{bc}^{+}\to\Xi_{cc}^{++}\pi^{-}$, $\Xi_{bc}^{+}\to\Xi_{cc}^{+}\pi^{0}$, $\Xi_{bc}^{0}\to\Xi_{cc}^{+}\pi^{-}$, $\Omega_{bc}^{0}\to\Omega_{cc}^{+}\pi^{-}$, and $\Omega_{bc}^{0}\to\Xi_{cc}^{+}K^{-}$ decay channels within the framework of the NRQM.

\subsection{The decay amplitudes of $W$-emission diagrams}
\label{sec2.2}

\begin{figure*}[htbp]\centering
  \includegraphics[width=110mm]{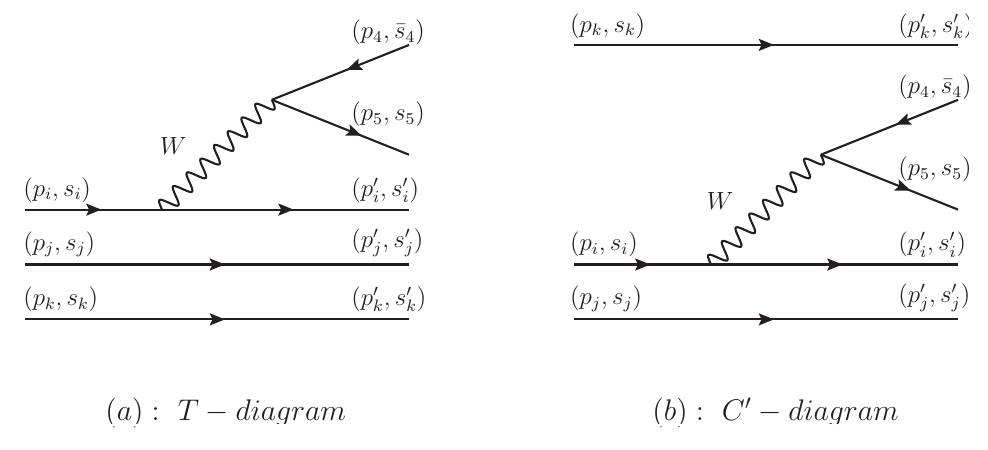}\\
  \caption{The kinematic assignments for the $W$-emission process. Panels (a) and (b) show the $T$ and $C^{\prime}$ diagrams, respectively.}
  \label{fig:13}
\end{figure*}

With the kinematic assignments shown in Fig.~\ref{fig:13}, the effective weak Hamiltonian for the quark-level $W$-emission transition $b\to{cd\bar{u}}$ can be written as
\begin{equation}
\begin{split}
\mathcal{H}_{\text{weak},1\to3}=&\frac{G_{F}}{\sqrt{2}}V_{cb}V_{ud}^{*}\frac{1}{(2\pi)^{3}}
\delta^{3}(\pmb{p}_{i}-\pmb{p}_{i}^{\prime}-\pmb{p}_{4}-\pmb{p}_{5})\\
&\times\hat{\alpha}_{i}^{(+)}\hat{I}_{P}\Big{[}c_{1}(\mu)\hat{\mathcal{O}}_{1}+c_{2}(\mu)\hat{\mathcal{O}}_{2}\Big{]}.
\label{eq:Heff123}
\end{split}
\end{equation}
Here, $\pmb{p}_{i}$ and $\pmb{p}_{i}^{\prime}$ denote the three-momenta of the incoming $b$ quark and the outgoing $c$ quark, respectively. The three-momenta of the $d\bar{u}$ quark pair produced at the weak vertex are labeled by $\pmb{p}_{5}$ and $\pmb{p}_{4}$, respectively. Besides, $\hat{\alpha}_{i}^{(+)}\vert{b}\rangle=\vert{c}\rangle$ is the flavor-changing operator.

In the nonrelativistic limit, the effective Hamiltonian~\eqref{eq:Heff123} associated with the operator $\hat{\mathcal{O}}_{1}$ can be decomposed into PC and PV parts, \textit{i.e.,}~\cite{Niu:2020gjw,Niu:2021qcc,Li:2025mxz,Niu:2025lgt,Li:2025noz,Li:2026kxp}
\begin{widetext}
\begin{equation}
\begin{split}
\mathcal{H}_{\text{weak},1\to3,1}^{\text{PC}}=&\frac{G_{F}}{\sqrt{2}}V_{cb}V_{ud}^{*}\frac{1}{(2\pi)^{3}}\delta^{3}(\pmb{p}_{i}-\pmb{p}_{i}^{\prime}-\pmb{p}_{4}-\pmb{p}_{5})
\Bigg{\{}\langle{s_{z,i}^{\prime}}\vert{I}\vert{s_{z,i}}\rangle\langle{s_{z,5}\bar{s}_{z,4}}\vert{\pmb{\sigma}}\vert{0}\rangle\Bigg{(}\frac{\pmb{p}_{5}}{2m_{5}}+\frac{\pmb{p}_{4}}{2m_{4}}\Bigg{)}\\
&-\Bigg{[}\Bigg{(}\frac{\pmb{p}_{i}^{\prime}}{2m_{i}^{\prime}}+\frac{\pmb{p}_{i}}{2m_{i}}\Bigg{)}\langle{s_{z,i}^{\prime}}\vert{I}\vert{s_{z,i}}\rangle-i\langle{s_{z,i}^{\prime}}\vert{\pmb{\sigma}}\vert{s_{z,i}}\rangle\times\Bigg{(}\frac{\pmb{p}_{i}}{2m_{i}}-\frac{\pmb{p}_{i}^{\prime}}{2m_{i}^{\prime}}\Bigg{)}\Bigg{]}\langle{s_{z,5}\bar{s}_{z,4}}\vert{\pmb{\sigma}}\vert{0}\rangle\\
&-\langle{s_{z,i}^{\prime}}\vert{\pmb{\sigma}}\vert{s_{z,i}}\rangle\Bigg{[}\Bigg{(}\frac{\pmb{p}_{5}}{2m_{5}}+\frac{\pmb{p}_{4}}{2m_{4}}\Bigg{)}\langle{s_{z,5}\bar{s}_{z,4}}\vert{I}\vert{0}\rangle-i\langle{s_{z,5}\bar{s}_{z,4}}\vert{\pmb{\sigma}}\vert{0}\rangle\times\Bigg{(}\frac{\pmb{p}_{4}}{2m_{4}}-\frac{\pmb{p}_{5}}{2m_{5}}\Bigg{)}\Bigg{]}\\
&+\langle{s_{z,i}^{\prime}}\vert{\pmb{\sigma}}\vert{s_{z,i}}\rangle\Bigg{(}\frac{\pmb{p}_{i}^{\prime}}{2m_{i}^{\prime}}+\frac{\pmb{p}_{i}}{2m_{i}}\Bigg{)}\langle{s_{z,5}\bar{s}_{z,4}}\vert{I}\vert{0}\rangle\Bigg{\}}\hat{\alpha}_{i}^{(+)}\hat{I}_{P},\\
\mathcal{H}_{\text{weak},1\to3,1}^{\text{PV}}=&\frac{G_{F}}{\sqrt{2}}V_{cb}V_{ud}^{*}\frac{1}{(2\pi)^{3}}\delta^{3}(\pmb{p}_{i}-\pmb{p}_{i}^{\prime}-\pmb{p}_{4}-\pmb{p}_{5})
\Bigg{(}-\langle{s_{z,i}^{\prime}}\vert{I}\vert{s_{z,i}}\rangle\langle{s_{z,5}\bar{s}_{z,4}}\vert{I}\vert{0}\rangle\\
&+\langle{s_{z,i}^{\prime}}\vert{\pmb{\sigma}}\vert{s_{z,i}}\rangle\langle{s_{z,5}\bar{s}_{z,4}}\vert{\pmb{\sigma}}\vert{0}\rangle\Bigg{)}\hat{\alpha}_{i}^{(+)}\hat{I}_{P},
\label{eq:H13}
\end{split}
\end{equation}
where $I$ is the $2\times2$ identity matrix, and $\pmb{\sigma}=(\sigma^{1},\sigma^{2},\sigma^{3})$ are the Pauli matrices. In addition, $\vert{s_{z,i}}\rangle$ denotes a shorthand for $\vert{s_{i},s_{z,i}}\rangle$, representing the spin of the $i$th quark. The effective Hamiltonian $\mathcal{H}_{\text{weak},1\to3,2}^{\text{PC},\text{PV}}$ associated with operator $\hat{\mathcal{O}}_{2}$ can be obtained from Eq.~\eqref{eq:H13} through the replacements $(p_{i}^{\prime},m_{i}^{\prime})\leftrightarrow(p_{5},m_{5})$ and $(s_{z,i}^{\prime}){\leftrightarrow}(s_{z,5})$. Moreover, a relative minus sign arises from recording the outgoing-quark creation operators, \textit{i.e.,}
\begin{equation}
\mathcal{H}_{\text{weak},1\to3,2}^{\text{PC},\text{PV}}=
-\mathcal{H}_{\text{weak},1\to3,1}^{\text{PC},\text{PV}}
\Big{\vert}_{(p_{i}^{\prime},m_{i}^{\prime},s_{z,i}^{\prime}){\leftrightarrow}(p_{5},m_{5},s_{z,5})}.
\end{equation}

For the $W$-emission diagrams, namely $T$ and $C^{\prime}$, the corresponding decay amplitudes for the $\mathcal{B}_{i}(\pmb{P}_{i};J^{i},J_{z}^{i})\to\mathcal{B}_{f}(\pmb{P}_{f};J^{f},J_{z}^{f})+P(\pmb{k})$ process read
\begin{eqnarray}
\label{eq:Tamplitude}
\mathcal{M}_{T,\text{PC}(\text{PV})}^{J_{z}^{f},J_{z}^{i}}&=&\langle{\mathcal{B}_{f}(\pmb{P}_{f};J^{f},J_{z}^{f})P(\pmb{k})}{\vert}
\Big{[}c_{1}(\mu)\mathcal{H}_{\text{weak},1\to3,1}^{\text{PC}(\text{PV})}+\frac{c_{2}(\mu)}{N_{c}}\mathcal{H}_{\text{weak},1\to3,2}^{\text{PC}(\text{PV})}\Big{]}
{\vert}{\mathcal{B}_{i}(\pmb{P}_{i};J^{i},J_{z}^{i})}\rangle,\\
\label{eq:Cprimamplitude}
\mathcal{M}_{C^{\prime},\text{PC}(\text{PV})}^{J_{z}^{f},J_{z}^{i}}&=&\langle{\mathcal{B}_{f}(\pmb{P}_{f};J^{f},J_{z}^{f})P(\pmb{k})}{\vert}
\Big{[}\frac{c_{1}(\mu)}{N_{c}}\mathcal{H}_{\text{weak},1\to3,1}^{\text{PC}(\text{PV})}-\frac{c_{2}(\mu)}{N_{c}}\mathcal{H}_{\text{weak},1\to3,2}^{\text{PC}(\text{PV})}\Big{]}
{\vert}{\mathcal{B}_{i}(\pmb{P}_{i};J^{i},J_{z}^{i})}\rangle,
\end{eqnarray}
respectively, where $N_{c}=3$ denotes the number of colors with the factor $1/N_{c}$ accounting for color suppression. Taking the $T$ diagram as an example, the decay amplitude~\eqref{eq:Tamplitude} can be decomposed into spin-flavor and spatial matrix elements, \textit{i.e.,}
\begin{equation}
\begin{split}
\mathcal{M}_{T,\text{PC}(\text{PV})}^{J_{z}^{f},J_{z}^{i}}=&\big{\langle}{\mathcal{B}_{f}(\pmb{P}_{f};J^{f},J_{z}^{f})P(\pmb{k})}{\vert}
\Big{[}c_{1}(\mu)\mathcal{H}_{\text{weak},1\to3,1}^{\text{PC}(\text{PV})}+\frac{c_{2}(\mu)}{N_{c}}\mathcal{H}_{\text{weak},1\to3,2}^{\text{PC}(\text{PV})}\Big{]}
{\vert}{\mathcal{B}_{i}(\pmb{P}_{i};J^{i},J_{z}^{i})}\big{\rangle}\\
=&\sum_{L_{z}^{f},S_{z}^{f},L_{z}^{i},S_{z}^{i}}
\langle{L^{f},L_{z}^{f};S^{f},S_{z}^{f}}\vert{J^{f},J_{z}^{f}}\rangle\langle{L^{i},L_{z}^{i};S^{i},S_{z}^{i}}\vert{J^{i},J_{z}^{i}}\rangle\\
&\times\Big{[}
c_{1}(\mu)\big{\langle}\phi_{f}\chi_{f}^{S^{f},S_{z}^{f}};\phi_{P}\chi_{P}\vert\hat{\mathcal{O}}_{1\to3,1}^{\text{spin}}\hat{\mathcal{O}}_{1\to3,1}^{\text{flavor}}\vert\phi_{i}\chi_{i}^{S^{i},S_{z}^{i}}\big{\rangle}
\big{\langle}\psi_{P}(\pmb{k})\psi_{L^{f},L_{z}^{f}}(\pmb{P}_{f})\vert{\hat{\mathcal{O}}_{1\to3,1}^{\text{spatial}}}\vert\psi_{L^{i},L_{z}^{i}}(\pmb{P}_{i})\big{\rangle}\\
&+\frac{c_{2}(\mu)}{N_{c}}\big{\langle}\phi_{f}\chi_{f}^{S^{f},S_{z}^{f}};\phi_{P}\chi_{P}\vert\hat{\mathcal{O}}_{1\to3,2}^{\text{spin}}\hat{\mathcal{O}}_{1\to3,2}^{\text{flavor}}\vert\phi_{i}\chi_{i}^{S^{i},S_{z}^{i}}\big{\rangle}
\big{\langle}\psi_{P}(\pmb{k})\psi_{L^{f},L_{z}^{f}}(\pmb{P}_{f})\vert{\hat{\mathcal{O}}_{1\to3,2}^{\text{spatial}}}\vert\psi_{L^{i},L_{z}^{i}}(\pmb{P}_{i})\big{\rangle}
\Big{]},
\label{eq:amplitudes1}
\end{split}
\end{equation}
where $\langle{S,S_{z};L,L_{z}}\vert{J,J_{z}}\rangle$ is the Clebsch-Gordan coefficient, while $\phi$, $\chi$ and $\psi$ denote the flavor, spin and spatial wave functions of the corresponding hadrons, respectively. The color-overlap factor has been incorporated into the factor $1/N_{c}$. The explicit expressions for the decay amplitudes for the $C^{\prime}$ diagram can be decomposed in an analogous manner. For clarity and conciseness, their explicit expressions are not repeated here.

The spatial overlap integral in decay amplitude \eqref{eq:amplitudes1} can be expressed as
\begin{equation}
\begin{split}
\mathcal{I}_{T,i}^{L^{f},L_{z}^{f};L^{i},L_{z}^{i}}=&\langle{\psi_{P}(\pmb{k})\psi_{L^{f},L_{z}^{f}}(\pmb{P}_{f})}\vert\hat{\mathcal{O}}_{1\to3,i}^{\text{spatial}}(\{\pmb{p}\})\vert{\psi_{L^{i},L_{z}^{i}}(\pmb{P}_{i})}\rangle\\
=&\int{d\pmb{p}_{i}d\pmb{p}_{j}d\pmb{p}_{k}
d\pmb{p}_{i}^{\prime}d\pmb{p}_{j}^{\prime}d\pmb{p}_{k}^{\prime}
d\pmb{p}_{4}d\pmb{p}_{5}}
\delta^{3}(\pmb{p}_{i}-\pmb{p}_{4}-\pmb{p}_{5}-\pmb{p}_{i}^{\prime})
\delta^{3}(\pmb{p}_{j}-\pmb{p}_{j}^{\prime})\delta^{3}(\pmb{p}_{k}-\pmb{p}_{k}^{\prime})\\
&\times\delta^{3}(\pmb{P}_{i}-\pmb{p}_{i}-\pmb{p}_{j}-\pmb{p}_{k})
\delta^{3}(\pmb{P}_{f}-\pmb{p}_{i}^{\prime}-\pmb{p}_{j}^{\prime}-\pmb{p}_{k}^{\prime})
\delta^{3}(\pmb{k}-\pmb{p}_{5}-\pmb{p}_{4})\\
&\times\psi^{*}_{P}(\pmb{p}_{5},\pmb{p}_{4})
\psi_{L^{f},L_{z}^{f}}^{*}(\pmb{p}_{i}^{\prime},\pmb{p}_{j}^{\prime},\pmb{p}_{k}^{\prime})
\mathcal{O}_{1\to3,i}^{\text{spatial}}(\{\pmb{p}\})
\psi_{L^{i},L_{z}^{i}}(\pmb{p}_{i},\pmb{p}_{j},\pmb{p}_{k}),
\end{split}
\end{equation}
where $\{\pmb{p}\}=\{\pmb{p}_{i}^{(\prime)},\pmb{p}_{4},\pmb{p}_{5}\}$. Similarly, the spatial overlap integral in $C^{\prime}$ process reads
\begin{equation}
\begin{split}
\mathcal{I}_{C^{\prime},i}^{L^{f},L_{z}^{f};L^{i},L_{z}^{i}}=&\langle{\psi_{P}(\pmb{k})\psi_{L^{f},L_{z}^{f}}(\pmb{P}_{f})}\vert\hat{\mathcal{O}}_{1\to3,i}^{\text{spatial}}(\{\pmb{p}\})\vert{\psi_{L^{i},L_{z}^{i}}(\pmb{P}_{i})}\rangle\\
=&\int{d\pmb{p}_{i}d\pmb{p}_{j}d\pmb{p}_{k}
d\pmb{p}_{i}^{\prime}d\pmb{p}_{j}^{\prime}d\pmb{p}_{k}^{\prime}
d\pmb{p}_{4}d\pmb{p}_{5}}
\delta^{3}(\pmb{p}_{i}-\pmb{p}_{4}-\pmb{p}_{5}-\pmb{p}_{i}^{\prime})
\delta^{3}(\pmb{p}_{j}-\pmb{p}_{j}^{\prime})\delta^{3}(\pmb{p}_{k}-\pmb{p}_{k}^{\prime})\\
&\times\delta^{3}(\pmb{P}_{i}-\pmb{p}_{i}-\pmb{p}_{j}-\pmb{p}_{k})
\delta^{3}(\pmb{P}_{f}-\pmb{p}_{i}^{\prime}-\pmb{p}_{j}^{\prime}-\pmb{p}_{5})
\delta^{3}(\pmb{k}-\pmb{p}_{k}^{\prime}-\pmb{p}_{4})\\
&\times\psi^{*}_{P}(\pmb{p}_{k}^{\prime},\pmb{p}_{4})
\psi_{L^{f},L_{z}^{f}}^{*}(\pmb{p}_{i}^{\prime},\pmb{p}_{j}^{\prime},\pmb{p}_{5})
\mathcal{O}_{1\to3,i}^{\text{spatial}}(\{\pmb{p}\})
\psi_{L^{i},L_{z}^{i}}(\pmb{p}_{i},\pmb{p}_{j},\pmb{p}_{k}).
\end{split}
\end{equation}
\end{widetext}
The operator $\mathcal{O}_{1\to3,i}^{\text{spatial}}(\{\pmb{p}\})$ represents the spatial 
part of the corresponding weak interaction operator, and it is the function of $\{\pmb{p}\}/(2m)$ for $\text{PC}$ amplitudes, whereas $\mathcal{O}_{1\to3,i}^{\text{spatial}}(\{\pmb{p}\})\equiv1$ for $\text{PV}$ amplitudes.

The evaluation of these spatial overlap integrals requires the spatial wave functions of both double-heavy baryons and pseudoscalar mesons involved in decay processes. For the pseudoscalar meson, we employ the Gaussian wave function, \textit{i.e.,}
\begin{equation}
\psi_{P}(\pmb{k}_{1},\pmb{k}_{2})=\frac{1}{\pi^{3/4}R_{P}^{3/2}}\exp\big{[}-\frac{(\pmb{k}_{1}-\pmb{k}_{2})^{2}}{8R_{P}^{2}}\big{]},
\label{eq:mesonwavefunction}
\end{equation}
where $R_{\pi}=0.28~\text{GeV}$ and $R_{K}=0.50~\text{GeV}$~\cite{Niu:2020gjw,Niu:2021qcc,Li:2025noz,Li:2026kxp}. Moreover, for the spatial wave functions of double-heavy baryons, we adopt the expression as
\begin{equation}
\begin{split}
\psi_{L,L_{z}}(\pmb{k}_{1},\pmb{k}_{2},\pmb{k}_{3})=&\sum_{n_{\rho},n_{\lambda}}\sum_{m_{\rho},m_{\lambda}}\langle{l_{\rho},m_{\rho};l_{\lambda},m_{\lambda}}\vert{L,L_{z}}\rangle\\
\times&{c^{(n_{\rho},n_{\lambda})}}\psi_{n_{\rho},l_{\rho},m_{\rho}}(\pmb{k}_{\rho})\psi_{n_{\lambda},l_{\lambda},m_{\lambda}}(\pmb{k}_{\lambda}),
\label{eq:wavefunctions}
\end{split}
\end{equation}
where the Jacobi momenta of $\rho$- and $\lambda$-modes are defined as
\begin{equation}
\begin{split}
\pmb{k}_{\rho}=&\frac{m_{1}\pmb{k}_{2}-m_{2}\pmb{k}_{1}}{m_{1}+m_{2}},\\
\pmb{k}_{\lambda}=&\frac{(m_{1}+m_{2})\pmb{k}_{3}-m_{3}(\pmb{k}_{1}+\pmb{k}_{2})}{m_{1}+m_{2}+m_{3}},
\end{split}
\end{equation}
respectively. In constructing the double-heavy baryon wave functions, as shown in Sec.~\ref{sec3}, the double-charmed baryon is treated as a bound state composed of a $cc$ subsystem and a light quark, whereas the bottom-charmed baryon is treated as a bound state composed of a $bc$ subsystem and a light quark. Besides, the $\psi_{n,l,m}(\pmb{k})$ is adopted as Gaussian basis function~\cite{Hiyama:2003cu}
\begin{equation}
\begin{split}
\psi_{n,l,m}(\pmb{k})=&N_{nl}~k^{l}~e^{-\nu_{n}k^{2}}Y_{lm}(\hat{\pmb{k}}),\\
N_{nl}=&\Bigg{(}\frac{2^{l+2}(2\nu_{n})^{l+3/2}}{\sqrt{\pi}(2l+1)!!}\Bigg{)}^{1/2},
\label{eq:GaussianBasis}
\end{split}
\end{equation}
where $k\equiv\vert\pmb{k}\vert$, $\hat{\pmb{k}}=\pmb{k}/k$ is the corresponding unit vector, and $\nu_{n}$ denotes the Gaussian size parameter. In Eq.~\eqref{eq:wavefunctions}, the $c^{(n_{\rho},n_{\lambda})}$ denotes the Gaussian expansion coefficients, which will be determined dynamically for the relevant charmed baryons by solving the three-quark Schr\"{o}dinger equation, as described in Sec.~\ref{sec3}.

The spin-flavor matrix elements appearing in the $T$ and $C^{\prime}$ processes can be evaluated using the spin and flavor wave functions of the initial and final baryons and pseudoscalar meson. The details of the calculation are collected in Appendix~\ref{app01}. Our results for the $T$ and $C^{\prime}$ processes are presented in Tables~\ref{tab:Tfactor} and \ref{tab:Cprimfactor}, respectively.

\begin{table}[htbp]\centering
\caption{The spin-flavor matrix elements of PC (up panel) and PV (bottom panel) amplitudes for $T$ diagram, where $\mathcal{B}_{bc}=\{\Xi_{bc}^{+},\Xi_{bc}^{0},\Omega_{bc}^{0}\}$, 
$\mathcal{B}_{bc}^{\prime}=\{\Xi_{bc}^{\prime+},\Xi_{bc}^{\prime0},\Omega_{bc}^{\prime0}\}$ and $\mathcal{B}_{cc}=\{\Xi_{cc}^{++},\Xi_{cc}^{+},\Omega_{cc}^{+}\}$. For simplicity, the spin and flavor wave functions of pseudoscalar meson is omitted here.}
\label{tab:Tfactor}
\renewcommand\arraystretch{1.25}
\begin{tabular*}{76mm}{c@{\extracolsep{\fill}}cc}
\toprule[1pt]
\toprule[0.5pt]
\specialrule{0em}{1pt}{1pt}
matrix elements
&$\langle{\mathcal{B}_{cc}}{\downarrow}\vert\hat{\mathcal{O}}\vert{\mathcal{B}_{bc}}{\downarrow}\rangle$  &$\langle{\mathcal{B}_{cc}}{\downarrow}\vert\hat{\mathcal{O}}\vert{\mathcal{B}_{bc}^{\prime}}{\downarrow}\rangle$\\
\specialrule{0em}{1pt}{1pt}
\midrule[0.5pt]
$\langle{s_{z,i}^{\prime}}\vert{I}\vert{s_{z,i}}\rangle\langle{s_{z,5}\bar{s}_{z,4}}\vert{\sigma_{z}}\vert{0}\rangle$  &$0$  &$0$\\
$\langle{s_{z,i}^{\prime}}\vert{\sigma_{z}}\vert{s_{z,i}}\rangle\langle{s_{z,5}\bar{s}_{z,4}}\vert{I}\vert{0}\rangle$  &$-\sqrt{\frac{2}{3}}$  &$\frac{2\sqrt{2}}{3}$\\
$(\langle{s_{z,i}^{\prime}}\vert{\pmb{\sigma}}\vert{s_{z,i}}\rangle\times\langle{s_{z,5}\bar{s}_{z,4}}\vert{\pmb{\sigma}}\vert{0}\rangle)_{z}$  &$0$  &$0$\\
\specialrule{0em}{1pt}{1pt}
$\langle{s_{z,5}}\vert{I}\vert{s_{z,i}}\rangle\langle{s_{z,i}^{\prime}\bar{s}_{z,4}}\vert{\sigma_{z}}\vert{0}\rangle$  &$-\frac{1}{\sqrt{6}}$  &$\frac{\sqrt{2}}{3}$\\
$\langle{s_{z,5}}\vert{\sigma_{z}}\vert{s_{z,i}}\rangle\langle{s_{z,i}^{\prime}\bar{s}_{z,4}}\vert{I}\vert{0}\rangle$  &$-\frac{1}{\sqrt{6}}$  &$\frac{\sqrt{2}}{3}$\\
$(\langle{s_{z,5}}\vert{\pmb{\sigma}}\vert{s_{z,i}}\rangle\times\langle{s_{z,i}^{\prime}\bar{s}_{z,4}}\vert{\pmb{\sigma}}\vert{0}\rangle)_{z}$  &$\sqrt{\frac{2}{3}}i$  &$-\frac{2\sqrt{2}}{3}i$\\
\specialrule{0em}{1pt}{1pt}
\midrule[0.5pt]
\specialrule{0em}{1pt}{1pt}
$\langle{s_{z,i}^{\prime}}\vert{I}\vert{s_{z,i}}\rangle\langle{s_{z,5}\bar{s}_{z,4}}\vert{I}\vert{0}\rangle$  &$0$  &$-\sqrt{2}$\\
$\langle{s_{z,i}^{\prime}}\vert{\sigma_{x}}\vert{s_{z,i}}\rangle\langle{s_{z,5}\bar{s}_{z,4}}\vert{\sigma_{x}}\vert{0}\rangle$  &$0$  &$0$\\
$\langle{s_{z,i}^{\prime}}\vert{\sigma_{y}}\vert{s_{z,i}}\rangle\langle{s_{z,5}\bar{s}_{z,4}}\vert{\sigma_{y}}\vert{0}\rangle$  &$0$  &$0$\\
$\langle{s_{z,i}^{\prime}}\vert{\sigma_{z}}\vert{s_{z,i}}\rangle\langle{s_{z,5}\bar{s}_{z,4}}\vert{\sigma_{z}}\vert{0}\rangle$  &$0$  &$0$\\
\specialrule{0em}{1pt}{1pt}
$\langle{s_{z,5}}\vert{I}\vert{s_{z,i}}\rangle\langle{s_{z,i}^{\prime}\bar{s}_{z,4}}\vert{I}\vert{0}\rangle$  &$0$  &$-\frac{1}{\sqrt{2}}$\\
$\langle{s_{z,5}}\vert{\sigma_{x}}\vert{s_{z,i}}\rangle\langle{s_{z,i}^{\prime}\bar{s}_{z,4}}\vert{\sigma_{x}}\vert{0}\rangle$  &$0$  &$-\frac{1}{\sqrt{2}}$\\
$\langle{s_{z,5}}\vert{\sigma_{y}}\vert{s_{z,i}}\rangle\langle{s_{z,i}^{\prime}\bar{s}_{z,4}}\vert{\sigma_{y}}\vert{0}\rangle$  &$0$  &$-\frac{1}{\sqrt{2}}$\\
$\langle{s_{z,5}}\vert{\sigma_{z}}\vert{s_{z,i}}\rangle\langle{s_{z,i}^{\prime}\bar{s}_{z,4}}\vert{\sigma_{z}}\vert{0}\rangle$  &$0$  &$-\frac{1}{\sqrt{2}}$\\
\bottomrule[0.5pt]
\bottomrule[1pt]
\end{tabular*}
\end{table}

\begin{table}[htbp]\centering
\caption{Same as Table~\ref{tab:Tfactor} but for $C^{\prime}$ diagram.}
\label{tab:Cprimfactor}
\renewcommand\arraystretch{1.25}
\begin{tabular*}{76mm}{c@{\extracolsep{\fill}}cccccc}
\toprule[1pt]
\toprule[0.5pt]
\specialrule{0em}{1pt}{1pt}
matrix elements
&$\langle{\mathcal{B}_{cc}}{\downarrow}\vert\hat{\mathcal{O}}\vert{\mathcal{B}_{bc}}{\downarrow}\rangle$  &$\langle{\mathcal{B}_{cc}}{\downarrow}\vert\hat{\mathcal{O}}\vert{\mathcal{B}_{bc}^{\prime}}{\downarrow}\rangle$\\
\specialrule{0em}{1pt}{1pt}
\midrule[0.5pt]
$\langle{s_{z,i}^{\prime}}\vert{I}\vert{s_{z,i}}\rangle\langle{s_{z,5}\bar{s}_{z,4}}\vert{\sigma_{z}}\vert{0}\rangle$  
&$0$  &$\frac{1}{3\sqrt{2}}$\\
$\langle{s_{z,i}^{\prime}}\vert{\sigma_{z}}\vert{s_{z,i}}\rangle\langle{s_{z,5}\bar{s}_{z,4}}\vert{I}\vert{0}\rangle$  
&$\frac{1}{\sqrt{6}}$  &$-\frac{\sqrt{2}}{3}$\\
$(\langle{s_{z,i}^{\prime}}\vert{\pmb{\sigma}}\vert{s_{z,i}}\rangle\times\langle{s_{z,5}\bar{s}_{z,4}}\vert{\pmb{\sigma}}\vert{0}\rangle)_{z}$  
&$\sqrt{\frac{2}{3}}i$  &$0$\\
\specialrule{0em}{1pt}{1pt}
$\langle{s_{z,5}}\vert{I}\vert{s_{z,i}}\rangle\langle{s_{z,i}^{\prime}\bar{s}_{z,4}}\vert{\sigma_{z}}\vert{0}\rangle$  
&$\frac{\sqrt{6}}{4}$  &$-\frac{1}{6\sqrt{2}}$\\
$\langle{s_{z,5}}\vert{\sigma_{z}}\vert{s_{z,i}}\rangle\langle{s_{z,i}^{\prime}\bar{s}_{z,4}}\vert{I}\vert{0}\rangle$  
&$-\frac{1}{2\sqrt{6}}$  &$-\frac{1}{6\sqrt{2}}$\\
$(\langle{s_{z,5}}\vert{\pmb{\sigma}}\vert{s_{z,i}}\rangle\times\langle{s_{z,i}^{\prime}\bar{s}_{z,4}}\vert{\pmb{\sigma}}\vert{0}\rangle)_{z}$  
&$-\frac{1}{\sqrt{6}}i$  &$\frac{1}{\sqrt{2}}i$\\
\specialrule{0em}{1pt}{1pt}
\midrule[0.5pt]
\specialrule{0em}{1pt}{1pt}
$\langle{s_{z,i}^{\prime}}\vert{I}\vert{s_{z,i}}\rangle\langle{s_{z,5}\bar{s}_{z,4}}\vert{I}\vert{0}\rangle$  
&$0$  &$\frac{1}{\sqrt{2}}$\\
$\langle{s_{z,i}^{\prime}}\vert{\sigma_{x}}\vert{s_{z,i}}\rangle\langle{s_{z,5}\bar{s}_{z,4}}\vert{\sigma_{x}}\vert{0}\rangle$  
&$-\frac{1}{\sqrt{6}}$  &$-\frac{\sqrt{2}}{3}$\\
$\langle{s_{z,i}^{\prime}}\vert{\sigma_{y}}\vert{s_{z,i}}\rangle\langle{s_{z,5}\bar{s}_{z,4}}\vert{\sigma_{y}}\vert{0}\rangle$  
&$-\frac{1}{\sqrt{6}}$  &$-\frac{\sqrt{2}}{3}$\\
$\langle{s_{z,i}^{\prime}}\vert{\sigma_{z}}\vert{s_{z,i}}\rangle\langle{s_{z,5}\bar{s}_{z,4}}\vert{\sigma_{z}}\vert{0}\rangle$  
&$-\frac{1}{\sqrt{6}}$  &$-\frac{\sqrt{2}}{3}$\\
\specialrule{0em}{1pt}{1pt}
$\langle{s_{z,5}}\vert{I}\vert{s_{z,i}}\rangle\langle{s_{z,i}^{\prime}\bar{s}_{z,4}}\vert{I}\vert{0}\rangle$  
&$-\frac{\sqrt{6}}{4}$  &$-\frac{1}{2\sqrt{2}}$\\
$\langle{s_{z,5}}\vert{\sigma_{x}}\vert{s_{z,i}}\rangle\langle{s_{z,i}^{\prime}\bar{s}_{z,4}}\vert{\sigma_{x}}\vert{0}\rangle$  
&$\frac{1}{2\sqrt{6}}$  &$\frac{5}{6\sqrt{2}}$\\
$\langle{s_{z,5}}\vert{\sigma_{y}}\vert{s_{z,i}}\rangle\langle{s_{z,i}^{\prime}\bar{s}_{z,4}}\vert{\sigma_{y}}\vert{0}\rangle$  
&$\frac{1}{2\sqrt{6}}$  &$\frac{5}{6\sqrt{2}}$\\
$\langle{s_{z,5}}\vert{\sigma_{z}}\vert{s_{z,i}}\rangle\langle{s_{z,i}^{\prime}\bar{s}_{z,4}}\vert{\sigma_{z}}\vert{0}\rangle$  
&$\frac{1}{2\sqrt{6}}$  &$\frac{5}{6\sqrt{2}}$\\
\bottomrule[0.5pt]
\bottomrule[1pt]
\end{tabular*}
\end{table}

After synthesizing the above discussion, especially combining the Eq.~\eqref{eq:relation11}, the nonvanishing decay amplitudes satisfy
\begin{equation}
\begin{split}
\mathcal{M}_{\text{PC}}^{-1/2,-1/2}=&-\mathcal{M}_{\text{PC}}^{1/2,1/2},\\
\mathcal{M}_{\text{PV}}^{-1/2,-1/2}=&\mathcal{M}_{\text{PV}}^{1/2,1/2},
\label{eq:relation1}
\end{split}
\end{equation}
for all three $W$-emission diagrams $T$, $C$, and $C^{\prime}$. In addition, we also have the relation $\mathcal{M}_{\text{PV},\text{PC}}^{-1/2,1/2}=\mathcal{M}_{\text{PV},\text{PC}}^{1/2,-1/2}=0$. Therefore, only one independent PC and one independent PV amplitude need to be evaluated explicitly for each $W$-emission diagram.\\

\subsection{The decay amplitudes of $W$-exchange diagrams in pole model}
\label{sec2.3}

\begin{figure}[htbp]\centering
  \includegraphics[width=55mm]{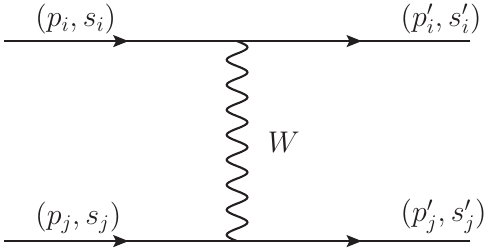}\\
  \caption{The kinematic conventions of $W$-exchange process.}
  \label{fig:22}
\end{figure}

We next turn to the evaluation of the decay amplitudes of $W$-exchange diagrams. Following the conventions shown in Fig.~\ref{fig:22}, the effective Hamiltonian for $W$-exchange process can be written as
\begin{equation}
\begin{split}
\mathcal{H}_{\text{weak},2\to2}=&\frac{G_{F}}{\sqrt{2}}V_{cb}V_{ud}^{*}
\frac{1}{(2\pi)^{3}}\delta^{3}(\pmb{p}_{i}^{\prime}+\pmb{p}_{j}^{\prime}-\pmb{p}_{i}-\pmb{p}_{j})\\
&\times\Big{[}c_{1}(\mu)\hat{\mathcal{O}}_{1}+c_{2}(\mu)\hat{\mathcal{O}}_{2}\Big{]}.
\end{split}
\end{equation}

In the nonrelativistic limit, the contribution associated with $\hat{\mathcal{O}}_{1}$ can be decomposed into PC and PV parts as~\cite{Niu:2020gjw,Niu:2021qcc,Li:2025mxz,Niu:2025lgt,Li:2025noz,Li:2026kxp}
\begin{widetext}
\begin{equation}
\begin{split}
\mathcal{H}_{\text{weak},2\to2,1}^{\text{PC}}=&\frac{G_{F}}{\sqrt{2}}V_{cb}V_{ud}^{*}\frac{1}{(2\pi)^{3}}\sum_{i{\neq}j}\hat{\alpha}_{i}^{(+)}\hat{\beta}_{j}^{(-)}\delta^{3}(\pmb{p}_{i}^{\prime}+\pmb{p}_{j}^{\prime}-\pmb{p}_{i}-\pmb{p}_{j})(1-\langle{s_{z,i}^{\prime}}\vert{\pmb{\sigma}_{i}}\vert{s_{z,i}}\rangle\langle{s_{z,j}^{\prime}}\vert{\pmb{\sigma}_{j}}\vert{s_{z,j}}\rangle),\\
\mathcal{H}_{\text{weak},2\to2,1}^{\text{PV}}=&\frac{G_{F}}{\sqrt{2}}V_{cb}V_{ud}^{*}\frac{1}{(2\pi)^{3}}\sum_{i{\neq}j}\hat{\alpha}_{i}^{(+)}\hat{\beta}_{j}^{(-)}\delta^{3}(\pmb{p}_{i}^{\prime}+\pmb{p}_{j}^{\prime}-\pmb{p}_{i}-\pmb{p}_{j})\\
&\times\Bigg{\{}-\big{(}\langle{s_{z,i}^{\prime}}\vert{\pmb{\sigma}_{i}}\vert{s_{z,i}}\rangle-\langle{s_{z,j}^{\prime}}\vert{\pmb{\sigma}_{j}}\vert{s_{z,j}}\rangle\big{)}\Bigg{[}\Bigg{(}\frac{\pmb{p}_{i}}{2m_{i}}-\frac{\pmb{p}_{j}}{2m_{j}}\Bigg{)}+\Bigg{(}\frac{\pmb{p}_{i}^{\prime}}{2m_{i}^{\prime}}-\frac{\pmb{p}_{j}^{\prime}}{2m_{j}^{\prime}}\Bigg{)}\Bigg{]}\\
&+i\big{(}\langle{s_{z,i}^{\prime}}\vert{\pmb{\sigma}_{i}}\vert{s_{z,i}}\rangle\times\langle{s_{z,j}^{\prime}}\vert{\pmb{\sigma}_{j}}\vert{s_{z,j}}\rangle\big{)}\Bigg{[}\Bigg{(}\frac{\pmb{p}_{i}}{2m_{i}}-\frac{\pmb{p}_{j}}{2m_{j}}\Bigg{)}-\Bigg{(}\frac{\pmb{p}_{i}^{\prime}}{2m_{i}^{\prime}}-\frac{\pmb{p}_{j}^{\prime}}{2m_{j}^{\prime}}\Bigg{)}\Bigg{]}\Bigg{\}},
\label{eq:Hamilton22}
\end{split}
\end{equation}
\end{widetext}
where $\hat{\alpha}_{i}^{(+)}$ and $\hat{\beta}_{j}^{(-)}$ are the flavor-changing operators acting on $i$th and $j$th quarks, respectively. In addition, the effective Hamiltonian $\mathcal{H}_{\text{weak},2\to2,2}^{\text{PC},\text{PV}}$ associated with $\hat{\mathcal{O}}_{2}$ can be obtained by taking the replacements $(p_{i}^{\prime},m_{i}^{\prime})\leftrightarrow(p_{j}^{\prime},m_{j}^{\prime})$ and $(s_{z,i}^{\prime}){\leftrightarrow}(s_{z,j}^{\prime})$ in $\mathcal{H}_{\text{weak},2\to2,1}^{\text{PC},\text{PV}}$.

\begin{figure}[htbp]\centering
  \includegraphics[width=80mm]{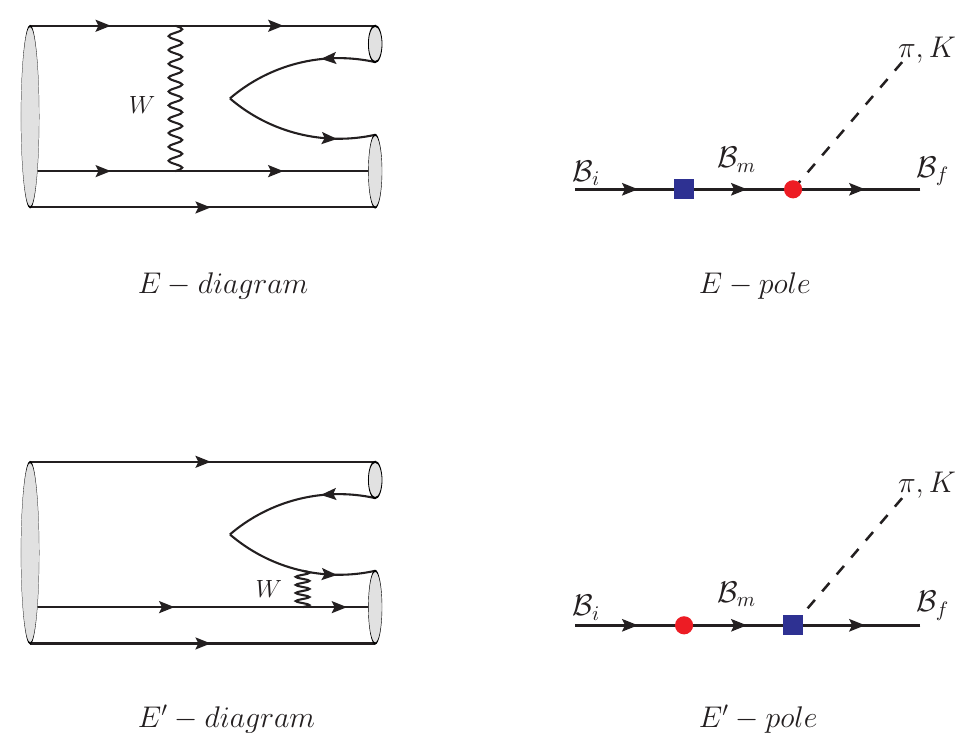}\\
  \caption{The $W$-exchange diagrams and corresponding pole diagrams, where the blue squares and red circles denotes weak and strong interaction vertices, respectively.}
  \label{fig:W}
\end{figure}

In this work, we employ the pole model to estimate the nonfactorizable $W$-exchange amplitudes. Within the assumption of pole model, the $W$-exchange amplitude can be expressed as a sum over intermediate baryon-pole contributions. The contribution of an intermediate baryon state $\mathcal{B}_{m}$ to the $W$-exchange amplitude can be written as~\cite{Niu:2020gjw,Niu:2021qcc,Li:2025noz,Li:2026kxp}
\begin{equation}
\begin{split}
i\mathcal{M}_{\mathcal{B}_{m}-pole}^{J_{z}^{f},J_{z}^{i}}=&\langle{\mathcal{B}_{f}(\pmb{P}_{f};J^{f},J_{z}^{f})}\vert{\mathcal{H}_{P}}\vert{\mathcal{B}_{m}(\pmb{P}_{i};J^{i},J_{z}^{i})}\rangle\\
&\times\frac{i}{\slashed{p}_{\mathcal{B}_{m}}-m_{\mathcal{B}_{m}}+\frac{i}{2}\Gamma_{\mathcal{B}_{m}}}\\
&\times\langle{\mathcal{B}_{m}(\pmb{P}_{i};J^{i},J_{z}^{i})}\vert{\mathcal{H}_{\text{weak},2\to2}}\vert{\mathcal{B}_{i}(\pmb{P}_{i};J^{i},J_{z}^{i})}\rangle,\\
\label{eq:amplitudes21}
\end{split}
\end{equation}
\begin{equation}
\begin{split}
i\mathcal{M}_{\mathcal{B}_{m}-pole}^{J_{z}^{f},J_{z}^{i}}=&\langle{\mathcal{B}_{f}(\pmb{P}_{f};J^{f},J_{z}^{f})}\vert{\mathcal{H}_{\text{weak},2\to2}}\vert{\mathcal{B}_{m}(\pmb{P}_{f};J^{f},J_{z}^{f})}\rangle\\
&\times\frac{i}{\slashed{p}_{\mathcal{B}_{m}}-m_{\mathcal{B}_{m}}+\frac{i}{2}\Gamma_{\mathcal{B}_{m}}}\\
&\times\langle{\mathcal{B}_{m}(\pmb{P}_{f};J^{f},J_{z}^{f})}\vert{\mathcal{H}_{P}}\vert{\mathcal{B}_{i}(\pmb{P}_{i};J^{i},J_{z}^{i})}\rangle,
\label{eq:amplitudes22}
\end{split}
\end{equation}
for $E$ and $E^{\prime}$ diagrams, respectively, as illustrated in Fig.~\ref{fig:W}. Here, we work in the rest frame of the initial baryon, with $\pmb{P}_{i}=0$, $\pmb{P}_{f}=-\pmb{k}$, and $\pmb{k}=(0,0,k)$. The symbol $\mathcal{B}_{m}$ denotes an intermediate baryon state with quantum numbers of $J^{P}=1/2^{+}$ or $1/2^{-}$. Particularly in the present calculation, the relevant intermediate baryon states are $\mathcal{B}_{m}=(\Xi_{c}^{(\prime)+},\Lambda_{c}^{+},\Sigma_{c}^{+})$ for $E_{1,2}$ diagrams, and $\mathcal{B}_{m}=(\Xi_{cc}^{+},\Omega_{cc}^{+})$ for $E^{\prime}$ diagrams, including the corresponding positive and negative-parity states when allowed.

In the numerical calculation, the approximation of propagator
\begin{equation}
\frac{1}{\slashed{p}-m+i\Gamma/2}\simeq\frac{2m}{p^{2}-m^{2}+i\Gamma m},
\end{equation}
is employed. Moreover, considering that the concerned intermediate charmed baryons are narrow, and $m\Gamma\ll\vert{p^{2}-m^{2}}\vert$, we further neglect the $i\Gamma{m}$ term in the numerical calculation.

The interaction Hamiltonian $\mathcal{H}_{P}$ describing the coupling between quarks and pseudoscalar meson is taken as
\begin{equation}
\mathcal{H}_{P}=\sum_{j}{\int}d{\pmb{x}}\frac{1}{f_{P}}\bar{q}_{j}(\pmb{x})\gamma_{\mu}\gamma_{5}q_{j}(\pmb{x})\partial^{\mu}\phi_{P}(\pmb{x}),
\end{equation}
where $f_{P}$ is the pseudoscalar meson decay constant, while $q(\pmb{x})$ and $\phi_{P}$ denote the quark and pseudoscalar meson fields, respectively. In the nonrelativistic limit, this effective Hamiltonian can be reduced as~\cite{Niu:2020gjw,Niu:2021qcc,Niu:2025lgt,Li:2025noz,Li:2026kxp}
\begin{equation}
\begin{split}
\mathcal{H}_{P}=&\frac{1}{\sqrt{(2\pi)^{3}2\omega_{P}}}\sum_{j}\frac{1}{f_{P}}\Bigg{[}\omega_{P}\bigg{(}\frac{\pmb{\sigma}\cdot\pmb{p}_{f}^{j}}{2m_{f}}+\frac{\pmb{\sigma}\cdot\pmb{p}_{i}^{j}}{2m_{i}}\bigg{)}-\pmb{\sigma}\cdot\pmb{k}\Bigg{]}\hat{I}_{P}^{j}\\
&\times\delta^{3}(\pmb{p}_{f}^{j}+\pmb{k}-\pmb{p}_{i}^{j}),
\end{split}
\end{equation}
where $\omega_{P}$ and $\pmb{k}$ are the energy and three-momentum of the pseudoscalar meson in the rest frame of the initial state, respectively. The $\pmb{p}_{i}^{j}$ and $\pmb{p}_{f}^{j}$ are the initial and final three-momentum of the $j$th quark, respectively. The operator $\hat{I}_{P}^{j}$, acting on the $j$th quark, is given explicitly by
\begin{equation}
\begin{split}
\hat{I}_{P}
=\left\{
\begin{array}{ll}
b_{u}^{\dagger}b_{d}, &\text{for}~\pi^{-},\\
{[}b_{u}^{\dagger}b_{u}-b_{d}^{\dagger}b_{d}{]}/\sqrt{2}, &\text{for}~\pi^{0},\\
b_{u}^{\dagger}b_{s}, &\text{for}~K^{-},\\
\end{array}
\right.
\end{split}
\end{equation}

Taking the pole contribution in Eq.~\eqref{eq:amplitudes21} as an example, the baryon weak transition matrix elements of PC and PV amplitudes can be evaluated by producing the integrations as
\begin{widetext}
\begin{equation}
\begin{split}
\langle{\mathcal{B}_{m}(\pmb{P}_{i};J^{i},J_{z}^{i})}\vert{\mathcal{H}_{\text{weak},2\to2,1(2)}^{\text{PC}}}\vert&{\mathcal{B}_{i}(\pmb{P}_{i};J^{i},J_{z}^{i})}\rangle=
(\pm1)\times\frac{G_{F}}{\sqrt{2}}V_{\text{CKM}}V_{\text{CKM}}^{\prime*}\frac{6}{(2\pi)^{3}}\int{d\pmb{p}_{1}}{d\pmb{p}_{2}}{d\pmb{p}_{3}}{d\pmb{p}_{1}^{\prime}}{d\pmb{p}_{2}^{\prime}}{d\pmb{p}_{3}^{\prime}}\delta^{3}(\pmb{p}_{3}^{\prime}-\pmb{p}_{3})\\
&\times\sum_{L_{z}^{i},L_{z}^{m}}\sum_{S_{z}^{i},S_{z}^{m}}\langle{L^{m},L_{z}^{m};S^{m},S_{z}^{m}}\vert{J^{i},J_{z}^{i}}\rangle\langle{L^{i},L_{z}^{i};S^{i},S_{z}^{i}}\vert{J^{i},J_{z}^{i}}\rangle\\
&\times\langle{\mathcal{B}_{m}(S^{m},S_{z}^{m})}{\vert}\hat{\alpha}_{1}^{(+)}\hat{\beta}_{2}^{(-)}\hat{O}_{2\to2,1(2)}^{\text{spin}}{\vert}{\mathcal{B}_{i}(S^{i},S_{z}^{i})}\rangle\delta^{3}(\pmb{p}_{1}^{\prime}+\pmb{p}_{2}^{\prime}-\pmb{p}_{1}-\pmb{p}_{2})\\
&\times\psi_{L^{m},L_{z}^{m}}^{*}(\pmb{p}_{1}^{\prime},\pmb{p}_{2}^{\prime},\pmb{p}_{3}^{\prime})\psi_{L^{i},L_{z}^{i}}(\pmb{p}_{1},\pmb{p}_{2},\pmb{p}_{3})
\delta^{3}(\pmb{P}_{i}-\pmb{p}_{1}-\pmb{p}_{2}-\pmb{p}_{3})\delta^{3}(\pmb{P}_{i}-\pmb{p}_{1}^{\prime}-\pmb{p}_{2}^{\prime}-\pmb{p}_{3}^{\prime}),
\label{eq:amplitudes2}
\end{split}
\end{equation}
\begin{equation}
\begin{split}
\langle{\mathcal{B}_{m}(\pmb{P}_{i};J^{i},J_{z}^{i})}\vert{\mathcal{H}_{\text{weak},2\to2,1(2)}^{\text{PV}}}\vert&{\mathcal{B}_{i}(\pmb{P}_{i};J^{i},J_{z}^{i})}\rangle=
(\pm1)\times\frac{G_{F}}{\sqrt{2}}V_{\text{CKM}}V_{\text{CKM}}^{\prime*}\frac{6}{(2\pi)^{3}}\int{d\pmb{p}_{1}}{d\pmb{p}_{2}}{d\pmb{p}_{3}}{d\pmb{p}_{1}^{\prime}}{d\pmb{p}_{2}^{\prime}}{d\pmb{p}_{3}^{\prime}}\delta^{3}(\pmb{p}_{3}^{\prime}-\pmb{p}_{3})\\
&\times\sum_{L_{z}^{i},L_{z}^{m}}\sum_{S_{z}^{i},S_{z}^{m}}\langle{L^{m},L_{z}^{m};S^{m},S_{z}^{m}}\vert{J^{i},J_{z}^{i}}\rangle\langle{L^{i},L_{z}^{i};S^{i},S_{z}^{i}}\vert{J^{i},J_{z}^{i}}\rangle\\
&\times\langle{\mathcal{B}_{m}(S^{m},S_{z}^{m})}\vert\hat{\alpha}_{1}^{(+)}\hat{\beta}_{2}^{(-)}\hat{\mathcal{O}}_{2\to2,1(2)}^{\text{spin}}\vert{\mathcal{B}_{i}(S^{i},S_{z}^{i})}\rangle\delta^{3}(\pmb{p}_{1}^{\prime}+\pmb{p}_{2}^{\prime}-\pmb{p}_{1}-\pmb{p}_{2})\\
&\times\psi_{L^{m},L_{z}^{m}}^{*}(\pmb{p}_{1}^{\prime},\pmb{p}_{2}^{\prime},\pmb{p}_{3}^{\prime})\mathcal{O}_{2\to2,1(2)}^{\text{spatial}}(\pmb{p}_{i})\psi_{L^{i},L_{z}^{i}}(\pmb{p}_{1},\pmb{p}_{2},\pmb{p}_{3})
\delta^{3}(\pmb{P}_{i}-\pmb{p}_{1}-\pmb{p}_{2}-\pmb{p}_{3})\delta^{3}(\pmb{P}_{i}-\pmb{p}_{1}^{\prime}-\pmb{p}_{2}^{\prime}-\pmb{p}_{3}^{\prime}),
\label{eq:amplitudes3}
\end{split}
\end{equation}
respectively. Here, the factor $\pm1$ arises from the color wave function overlap, while the factor $6$ accounts for the flavor symmetry factor.

\begin{table*}[htbp]\centering
\caption{The spin-flavor matrix elements for PC amplitudes of $W$-exchange diagrams.}
\label{tab:polefactorPC}
\renewcommand\arraystretch{1.15}
\begin{tabular*}{100mm}{c@{\extracolsep{\fill}}cc}
\toprule[1pt]
\toprule[0.5pt]
\specialrule{0em}{1pt}{1pt}
Matrix elements  &$\langle{\Xi_{cc}^{+}}{\downarrow}\vert\hat{\mathcal{O}}\vert{\Xi_{bc}^{+}}{\downarrow}\rangle$  &$\langle{\Xi_{cc}^{+}}{\downarrow}\vert\hat{\mathcal{O}}\vert{\Xi_{bc}^{\prime+}}{\downarrow}\rangle$\\
\specialrule{0em}{1pt}{1pt}
\midrule[0.5pt]
\specialrule{0em}{1pt}{1pt}
$\hat{\alpha}_{1}^{(+)}\hat{\beta}_{2}^{(-)}(1-\pmb{\sigma}_{1}\cdot\pmb{\sigma}_{2})$  
&$-\frac{1}{\sqrt{6}}$  &$-\frac{1}{\sqrt{2}}$\\
$\hat{\alpha}_{1}^{(+)}\hat{\beta}_{2}^{(-)}(1-\tilde{\pmb{\sigma}}_{1}\cdot\tilde{\pmb{\sigma}}_{2})$  
&$-\frac{1}{\sqrt{6}}$  &$-\frac{1}{\sqrt{2}}$\\
\bottomrule[0.5pt]
\bottomrule[1pt]
\end{tabular*}
\end{table*}

\begin{table*}[htbp]\centering
\caption{The spin-flavor matrix elements for PV amplitudes of $W$-exchange diagrams. The entries in braces correspond to the $x$, $y$ and $z$ components of the respective spin operators, in that order. The spin projection of the $S$-wave baryons is fixed at $S_{z}=-1/2$ and denoted by $\downarrow$. For the $P$-wave baryons, the $z$ component corresponds to $S_{z}=-1/2$, whereas the $x$ and $y$ components correspond to $S_{z}=+1/2$ for $S=1/2$ states and $S_{z}=(+1/2,-3/2)$ for $S=3/2$ states, with the later two values listed in parentheses in that order.}
\label{tab:polefactorPV}
\renewcommand\arraystretch{1.15}
\begin{tabular*}{150mm}{c@{\extracolsep{\fill}}ccc}
\toprule[1pt]
\midrule[0.5pt]
\specialrule{0em}{1pt}{1pt}
Matrix elements  
&${}_{^{2}\lambda}\langle{\Xi_{cc}^{+}}\vert\hat{\mathcal{O}}\vert{\Xi_{bc}^{+}}{\downarrow}\rangle$  
&${}_{^{4}\lambda}\langle{\Xi_{cc}^{+}}\vert\hat{\mathcal{O}}\vert{\Xi_{bc}^{+}}{\downarrow}\rangle$  
&${}_{^{2}\rho}\langle{\Xi_{cc}^{+}}\vert\hat{\mathcal{O}}\vert{\Xi_{bc}^{+}}{\downarrow}\rangle$\\
\specialrule{0em}{1pt}{1pt}
\midrule[0.5pt]
\specialrule{0em}{1pt}{1pt}
$-\hat{\alpha}_{1}^{(+)}\hat{\beta}_{2}^{(-)}(\pmb{\sigma}_{1}-\pmb{\sigma}_{2})_{x,y,z}$  
&$\{-\frac{1}{3\sqrt{6}},\frac{i}{3\sqrt{6}},\frac{1}{3\sqrt{6}}\}$  
&$\{(-\frac{1}{6\sqrt{3}},\frac{1}{6}),(\frac{i}{6\sqrt{3}},\frac{i}{6}),\frac{1}{3\sqrt{3}}\}$  
&$\{-\frac{1}{3\sqrt{2}},\frac{i}{3\sqrt{2}},\frac{1}{3\sqrt{2}}\}$\\
$i\hat{\alpha}_{1}^{(+)}\hat{\beta}_{2}^{(-)}(\pmb{\sigma}_{1}\times\pmb{\sigma}_{2})_{x,y,z}$  
&$\{-\frac{\sqrt{6}}{9},\frac{\sqrt{6}i}{9},\frac{\sqrt{6}}{9}\}$  
&$\{(\frac{1}{6\sqrt{3}},-\frac{1}{6}),(-\frac{i}{6\sqrt{3}},-\frac{i}{6}),-\frac{1}{3\sqrt{3}}\}$  
&$\{0,0,0\}$\\
$-\hat{\alpha}_{1}^{(+)}\hat{\beta}_{2}^{(-)}(\tilde{\pmb{\sigma}}_{1}-\tilde{\pmb{\sigma}}_{2})_{x,y,z}$  
&$\{-\frac{1}{3\sqrt{6}},\frac{i}{3\sqrt{6}},\frac{1}{3\sqrt{6}}\}$  
&$\{(-\frac{1}{6\sqrt{3}},\frac{1}{6}),(\frac{i}{6\sqrt{3}},\frac{i}{6}),\frac{1}{3\sqrt{3}}\}$  
&$\{\frac{1}{3\sqrt{2}},-\frac{i}{3\sqrt{2}},-\frac{1}{3\sqrt{2}}\}$\\
$i\hat{\alpha}_{1}^{(+)}\hat{\beta}_{2}^{(-)}(\tilde{\pmb{\sigma}}_{1}\times\tilde{\pmb{\sigma}}_{2})_{x,y,z}$  
&$\{-\frac{\sqrt{6}}{9},\frac{\sqrt{6}i}{9},\frac{\sqrt{6}}{9}\}$  
&$\{(\frac{1}{6\sqrt{3}},-\frac{1}{6}),(-\frac{i}{6\sqrt{3}},-\frac{i}{6}),-\frac{1}{3\sqrt{3}}\}$  
&$\{0,0,0\}$\\
\specialrule{0em}{1pt}{1pt}
\midrule[0.5pt]
\specialrule{0em}{1pt}{1pt}
Matrix elements  
&${}_{^{2}\lambda}\langle{\Xi_{cc}^{+}}\vert\hat{\mathcal{O}}\vert{\Xi_{bc}^{\prime+}}{\downarrow}\rangle$  
&${}_{^{4}\lambda}\langle{\Xi_{cc}^{+}}\vert\hat{\mathcal{O}}\vert{\Xi_{bc}^{\prime+}}{\downarrow}\rangle$  
&${}_{^{2}\rho}\langle{\Xi_{cc}^{+}}\vert\hat{\mathcal{O}}\vert{\Xi_{bc}^{\prime+}}{\downarrow}\rangle$\\
\specialrule{0em}{1pt}{1pt}
\midrule[0.5pt]
\specialrule{0em}{1pt}{1pt}
$-\hat{\alpha}_{1}^{(+)}\hat{\beta}_{2}^{(-)}(\pmb{\sigma}_{1}-\pmb{\sigma}_{2})_{x,y,z}$  
&$\{\frac{1}{3\sqrt{2}},-\frac{i}{3\sqrt{2}},-\frac{1}{3\sqrt{2}}\}$  
&$\{(-\frac{1}{6},\frac{1}{2\sqrt{3}}),(\frac{i}{6},\frac{i}{2\sqrt{3}}),\frac{1}{3}\}$  
&$\{-\frac{1}{3\sqrt{6}},\frac{i}{3\sqrt{6}},\frac{1}{3\sqrt{6}}\}$\\
$i\hat{\alpha}_{1}^{(+)}\hat{\beta}_{2}^{(-)}(\pmb{\sigma}_{1}\times\pmb{\sigma}_{2})_{x,y,z}$  
&$\{0,0,0\}$  
&$\{(\frac{1}{6},-\frac{1}{2\sqrt{3}}),(-\frac{i}{6},-\frac{i}{2\sqrt{3}}),-\frac{1}{3}\}$  
&$\{\frac{\sqrt{6}}{9},-\frac{\sqrt{6}i}{9},-\frac{\sqrt{6}}{9}\}$\\
$-\hat{\alpha}_{1}^{(+)}\hat{\beta}_{2}^{(-)}(\tilde{\pmb{\sigma}}_{1}-\tilde{\pmb{\sigma}}_{2})_{x,y,z}$  
&$\{\frac{1}{3\sqrt{2}},-\frac{i}{3\sqrt{2}},-\frac{1}{3\sqrt{2}}\}$  
&$\{(-\frac{1}{6},\frac{1}{2\sqrt{3}}),(\frac{i}{6},\frac{i}{2\sqrt{3}}),\frac{1}{3}\}$  
&$\{\frac{1}{3\sqrt{6}},-\frac{i}{3\sqrt{6}},-\frac{1}{3\sqrt{6}}\}$\\
$i\hat{\alpha}_{1}^{(+)}\hat{\beta}_{2}^{(-)}(\tilde{\pmb{\sigma}}_{1}\times\tilde{\pmb{\sigma}}_{2})_{x,y,z}$  
&$\{0,0,0\}$  
&$\{(\frac{1}{6},-\frac{1}{2\sqrt{3}}),(-\frac{i}{6},-\frac{i}{2\sqrt{3}}),-\frac{1}{3}\}$  
&$\{-\frac{\sqrt{6}}{9},\frac{\sqrt{6}i}{9},\frac{\sqrt{6}}{9}\}$\\
\specialrule{0em}{1pt}{1pt}
\midrule[0.5pt]
\specialrule{0em}{1pt}{1pt}
Matrix elements  
&$\langle{\Xi_{cc}^{+}}{\downarrow}\vert\hat{\mathcal{O}}\vert{\Xi_{bc}^{+}}\rangle_{^{2}\lambda}$  
&$\langle{\Xi_{cc}^{+}}{\downarrow}\vert\hat{\mathcal{O}}\vert{\Xi_{bc}^{+}}\rangle_{^{2}\rho}$  
&$\langle{\Xi_{cc}^{+}}{\downarrow}\vert\hat{\mathcal{O}}\vert{\Xi_{bc}^{+}}\rangle_{^{4}\rho}$\\
\specialrule{0em}{1pt}{1pt}
\midrule[0.5pt]
\specialrule{0em}{1pt}{1pt}
$-\hat{\alpha}_{1}^{(+)}\hat{\beta}_{2}^{(-)}(\pmb{\sigma}_{1}-\pmb{\sigma}_{2})_{x,y,z}$  
&$\{-\frac{1}{3\sqrt{6}},-\frac{i}{3\sqrt{6}},\frac{1}{3\sqrt{6}}\}$  
&$\{\frac{1}{3\sqrt{2}},\frac{i}{3\sqrt{2}},-\frac{1}{3\sqrt{2}}\}$  
&$\{(-\frac{1}{6},\frac{1}{2\sqrt{3}}),(-\frac{i}{6},-\frac{i}{2\sqrt{3}}),\frac{1}{3}\}$\\
$i\hat{\alpha}_{1}^{(+)}\hat{\beta}_{2}^{(-)}(\pmb{\sigma}_{1}\times\pmb{\sigma}_{2})_{x,y,z}$  
&$\{-\frac{\sqrt{6}}{9},-\frac{\sqrt{6}i}{9},\frac{\sqrt{6}}{9}\}$  
&$\{0,0,0\}$  
&$\{(-\frac{1}{6},\frac{1}{2\sqrt{3}}),(-\frac{i}{6},-\frac{i}{2\sqrt{3}}),\frac{1}{3}\}$\\
$-\hat{\alpha}_{1}^{(+)}\hat{\beta}_{2}^{(-)}(\tilde{\pmb{\sigma}}_{1}-\tilde{\pmb{\sigma}}_{2})_{x,y,z}$  
&$\{-\frac{1}{3\sqrt{6}},-\frac{i}{3\sqrt{6}},\frac{1}{3\sqrt{6}}\}$  
&$\{\frac{1}{3\sqrt{2}},\frac{i}{3\sqrt{2}},-\frac{1}{3\sqrt{2}}\}$  
&$\{(-\frac{1}{6},\frac{1}{2\sqrt{3}}),(-\frac{i}{6},-\frac{i}{2\sqrt{3}}),\frac{1}{3}\}$\\
$i\hat{\alpha}_{1}^{(+)}\hat{\beta}_{2}^{(-)}(\tilde{\pmb{\sigma}}_{1}\times\tilde{\pmb{\sigma}}_{2})_{x,y,z}$  
&$\{-\frac{\sqrt{6}}{9},-\frac{\sqrt{6}i}{9},\frac{\sqrt{6}}{9}\}$  
&$\{0,0,0\}$  
&$\{(-\frac{1}{6},\frac{1}{2\sqrt{3}}),(-\frac{i}{6},-\frac{i}{2\sqrt{3}}),\frac{1}{3}\}$\\
\specialrule{0em}{1pt}{1pt}
\midrule[0.5pt]
\specialrule{0em}{1pt}{1pt}
Matrix elements  
&$\langle{\Xi_{cc}^{+}}{\downarrow}\vert\hat{\mathcal{O}}\vert{\Xi_{bc}^{\prime+}}\rangle_{^{2}\lambda}$  
&$\langle{\Xi_{cc}^{+}}{\downarrow}\vert\hat{\mathcal{O}}\vert{\Xi_{bc}^{\prime+}}\rangle_{^{4}\lambda}$  
&$\langle{\Xi_{cc}^{+}}{\downarrow}\vert\hat{\mathcal{O}}\vert{\Xi_{bc}^{\prime+}}\rangle_{^{2}\rho}$\\
\specialrule{0em}{1pt}{1pt}
\midrule[0.5pt]
\specialrule{0em}{1pt}{1pt}
$-\hat{\alpha}_{1}^{(+)}\hat{\beta}_{2}^{(-)}(\pmb{\sigma}_{1}-\pmb{\sigma}_{2})_{x,y,z}$  
&$\{\frac{1}{3\sqrt{2}},\frac{i}{3\sqrt{2}},-\frac{1}{3\sqrt{2}}\}$  
&$\{(-\frac{1}{6},\frac{1}{2\sqrt{3}}),(-\frac{i}{6},-\frac{i}{2\sqrt{3}}),\frac{1}{3}\}$  
&$\{-\frac{1}{3\sqrt{6}},-\frac{i}{3\sqrt{6}},\frac{1}{3\sqrt{6}}\}$\\
$i\hat{\alpha}_{1}^{(+)}\hat{\beta}_{2}^{(-)}(\pmb{\sigma}_{1}\times\pmb{\sigma}_{2})_{x,y,z}$  
&$\{0,0,0\}$  
&$\{(-\frac{1}{6},\frac{1}{2\sqrt{3}}),(-\frac{i}{6},-\frac{i}{2\sqrt{3}}),\frac{1}{3}\}$  
&$\{-\frac{\sqrt{6}}{9},-\frac{\sqrt{6}i}{9},\frac{\sqrt{6}}{9}\}$\\
$-\hat{\alpha}_{1}^{(+)}\hat{\beta}_{2}^{(-)}(\tilde{\pmb{\sigma}}_{1}-\tilde{\pmb{\sigma}}_{2})_{x,y,z}$  
&$\{\frac{1}{3\sqrt{2}},\frac{i}{3\sqrt{2}},-\frac{1}{3\sqrt{2}}\}$  
&$\{(-\frac{1}{6},\frac{1}{2\sqrt{3}}),(-\frac{i}{6},-\frac{i}{2\sqrt{3}}),\frac{1}{3}\}$  
&$\{-\frac{1}{3\sqrt{6}},-\frac{i}{3\sqrt{6}},\frac{1}{3\sqrt{6}}\}$\\
$i\hat{\alpha}_{1}^{(+)}\hat{\beta}_{2}^{(-)}(\tilde{\pmb{\sigma}}_{1}\times\tilde{\pmb{\sigma}}_{2})_{x,y,z}$  
&$\{0,0,0\}$  
&$\{(-\frac{1}{6},\frac{1}{2\sqrt{3}}),(-\frac{i}{6},-\frac{i}{2\sqrt{3}}),\frac{1}{3}\}$  
&$\{-\frac{\sqrt{6}}{9},-\frac{\sqrt{6}i}{9},\frac{\sqrt{6}}{9}\}$\\
\bottomrule[0.5pt]
\bottomrule[1pt]
\end{tabular*}
\end{table*}

Using the spin-flavor conventions specified in Appendix~\ref{app02}, we evaluate the spin-flavor matrix elements accruing in Eqs.~(\ref{eq:amplitudes2}-\ref{eq:amplitudes3}). Our results for the PC and PV amplitudes are summarized in Tables~\ref{tab:polefactorPC} and \ref{tab:polefactorPV}, respectively. For compactness, the following shorthand notations
\begin{equation}
\begin{split}
\pmb{\sigma}_{1}\cdot\pmb{\sigma}_{2}\equiv&\langle{s_{z,1}^{\prime}}\vert{\pmb{\sigma}_{1}}\vert{s_{z,1}}\rangle\cdot\langle{s_{z,2}^{\prime}}\vert{\pmb{\sigma}_{2}}\vert{s_{z,2}}\rangle,\\
\tilde{\pmb{\sigma}}_{1}\cdot\tilde{\pmb{\sigma}}_{2}\equiv&\langle{s_{z,2}^{\prime}}\vert{\pmb{\sigma}_{1}}\vert{s_{z,1}}\rangle\cdot\langle{s_{z,1}^{\prime}}\vert{\pmb{\sigma}_{2}}\vert{s_{z,2}}\rangle,
\end{split}
\end{equation}
are adopted. Analogous shorthand notation is used for the $\pmb{\sigma}_{1}-\pmb{\sigma}_{2}$ and $\pmb{\sigma}_{1}\times\pmb{\sigma}_{2}$.

For the strong transition matrix element $\langle{\mathcal{B}_{f}(\pmb{P}_{f})}\vert{\mathcal{H}_{P}}\vert{\mathcal{B}_{m}(\pmb{P}_{i})}\rangle$, one obtains
\begin{equation}
\begin{split}
\langle{\mathcal{B}_{f}(\pmb{P}_{f};J^{f},J_{z}^{f})}\vert{\mathcal{H}_{P}}\vert&{\mathcal{B}_{m}(\pmb{P}_{i};J^{i},J_{z}^{i})}\rangle=\frac{1}{\sqrt{(2\pi)^{3}2\omega_{P}}}\frac{1}{f_{P}}
\int{d\pmb{p}_{1}}{d\pmb{p}_{2}}{d\pmb{p}_{3}}{d\pmb{p}_{1}^{\prime}}{d\pmb{p}_{2}^{\prime}}{d\pmb{p}_{3}^{\prime}}\delta^{3}(\pmb{p}_{1}^{\prime}-\pmb{p}_{1})\delta^{3}(\pmb{p}_{2}^{\prime}-\pmb{p}_{2})\\
&\times\sum_{L_{z}^{f},L_{z}^{m}}\sum_{S_{z}^{f},S_{z}^{m}}\langle{L^{f},L_{z}^{f};S^{f},S_{z}^{f}}\vert{J^{f},J_{z}^{f}}\rangle\langle{L^{m},L_{z}^{m};S^{m},S_{z}^{m}}\vert{J^{i},J_{z}^{i}}\rangle\\
&\times\langle{\mathcal{B}_{f}(S^{f},S_{z}^{f})}\vert\hat{I}_{P}(-\pmb{\sigma}\cdot\pmb{k})\vert{\mathcal{B}_{m}(S^{m},S_{z}^{m})}\rangle{\frac{\omega_{P}+2(m_{1}+m_{2}+m_{3})}{2(m_{1}+m_{2}+m_{3})}}\delta^{3}(\pmb{p}_{3}^{\prime}-\pmb{p}_{3}+\pmb{k})\\
&\times\psi_{L^{f},L_{z}^{f}}^{*}(\pmb{p}_{1}^{\prime},\pmb{p}_{2}^{\prime},\pmb{p}_{3}^{\prime})\psi_{L^{m},L_{z}^{m}}(\pmb{p}_{1},\pmb{p}_{2},\pmb{p}_{3})
\delta^{3}(\pmb{P}_{i}-\pmb{p}_{1}-\pmb{p}_{2}-\pmb{p}_{3})\delta^{3}(\pmb{P}_{f}-\pmb{p}_{1}^{\prime}-\pmb{p}_{2}^{\prime}-\pmb{p}_{3}^{\prime}).
\label{eq:amplitudes4}
\end{split}
\end{equation}
\end{widetext}
With the $z$ axis chosen along the momentum of the pseudoscalar meson, $\pmb{k}=(0,0,k)$, the spin-flavor matrix element can be reduced to
\begin{equation}
\begin{split}
\langle{\mathcal{B}^{\prime}(S^{\prime},S_{z}^{\prime})}&\vert\hat{I}_{P}(-\pmb{\sigma}\cdot\pmb{k})\vert{\mathcal{B}(S,S_{z})}\rangle\\
&=\langle{\mathcal{B}^{\prime}(S^{\prime},S_{z}^{\prime})}\vert\hat{I}_{P}\sigma_{z}\vert{\mathcal{B}(S,S_{z})}\rangle\times{(-k)}.
\label{eq:gA}
\end{split}
\end{equation}
Our results of the concerned spin-flavor matrix elements $\langle{\mathcal{B}^{\prime}{\downarrow}}\vert\hat{I}_{P}\sigma_{z}\vert{\mathcal{B}{\downarrow}}\rangle$ are presented in Table~\ref{tab:gA}.

\begin{table*}[htbp]\centering
\caption{Spin-flavor matrix elements $\langle{\mathcal{B}^{\prime}{\downarrow}}\vert\hat{I}_{P}\sigma_{z}\vert{\mathcal{B}{\downarrow}}\rangle$ defined in Eq.~\eqref{eq:gA}.}
\label{tab:gA}
\renewcommand\arraystretch{1.15}
\begin{tabular*}{160mm}{c@{\extracolsep{\fill}}ccccccc}
\toprule[1pt]
\toprule[0.5pt]
Matrix elements  &Values  &Matrix elements  &Values  &Matrix elements  &Values  &Matrix elements  &Values\\
\midrule[0.5pt]
\specialrule{0em}{1pt}{1pt}
\multicolumn{8}{l}{$E-diagrams$}\\
\specialrule{0em}{1pt}{1pt}
$\langle{\Xi_{cc}^{++}{\downarrow}}\vert\hat{I}_{\pi^{-}}\sigma_{z}\vert{\Xi_{cc}^{+}{\downarrow}}\rangle$   &$\frac{1}{3}$   
&$\langle{\Xi_{cc}^{++}{\downarrow}}\vert\hat{I}_{\pi^{-}}\sigma_{z}\vert{\Xi_{cc}^{+}{\downarrow}}\rangle_{^{2}\lambda}$   &$\frac{1}{3}$   
&$\langle{\Xi_{cc}^{++}{\downarrow}}\vert\hat{I}_{\pi^{-}}\sigma_{z}\vert{\Xi_{cc}^{+}{\downarrow}}\rangle_{^{4}\lambda}$   &$-\frac{2\sqrt{2}}{3}$   
&$\langle{\Xi_{cc}^{++}{\downarrow}}\vert\hat{I}_{\pi^{-}}\sigma_{z}\vert{\Xi_{cc}^{+}{\downarrow}}\rangle_{^{2}\rho}$   &$0$\\

$\langle{\Xi_{cc}^{+}{\downarrow}}\vert\hat{I}_{\pi^{0}}\sigma_{z}\vert{\Xi_{cc}^{+}{\downarrow}}\rangle$   &$-\frac{1}{3\sqrt{2}}$   
&$\langle{\Xi_{cc}^{+}{\downarrow}}\vert\hat{I}_{\pi^{0}}\sigma_{z}\vert{\Xi_{cc}^{+}{\downarrow}}\rangle_{^{2}\lambda}$   &$-\frac{1}{3\sqrt{2}}$   
&$\langle{\Xi_{cc}^{+}{\downarrow}}\vert\hat{I}_{\pi^{0}}\sigma_{z}\vert{\Xi_{cc}^{+}{\downarrow}}\rangle_{^{4}\lambda}$   &$\frac{2}{3}$   
&$\langle{\Xi_{cc}^{+}{\downarrow}}\vert\hat{I}_{\pi^{0}}\sigma_{z}\vert{\Xi_{cc}^{+}{\downarrow}}\rangle_{^{2}\rho}$   &$0$\\
\specialrule{0em}{1pt}{1pt}
\multicolumn{8}{l}{$E^{\prime}-diagrams$}\\
\specialrule{0em}{1pt}{1pt}
$\langle{\Xi_{bc}^{+}{\downarrow}}\vert\hat{I}_{\pi^{0}}\sigma_{z}\vert{\Xi_{bc}^{+}{\downarrow}}\rangle$   &$-\frac{1}{\sqrt{2}}$   
&${}_{^{2}\lambda}\langle{\Xi_{bc}^{+}{\downarrow}}\vert\hat{I}_{\pi^{0}}\sigma_{z}\vert{\Xi_{bc}^{+}{\downarrow}}\rangle$   &$-\frac{1}{\sqrt{2}}$   
&${}_{^{2}\rho}\langle{\Xi_{bc}^{+}{\downarrow}}\vert\hat{I}_{\pi^{0}}\sigma_{z}\vert{\Xi_{bc}^{+}{\downarrow}}\rangle$   &$0$   
&${}_{^{4}\rho}\langle{\Xi_{bc}^{+}{\downarrow}}\vert\hat{I}_{\pi^{0}}\sigma_{z}\vert{\Xi_{bc}^{+}{\downarrow}}\rangle$   &$0$\\
$\langle{\Xi_{bc}^{+}{\downarrow}}\vert\hat{I}_{\pi^{0}}\sigma_{z}\vert{\Xi_{bc}^{\prime+}{\downarrow}}\rangle$   &$0$   
&${}_{^{2}\lambda}\langle{\Xi_{bc}^{+}{\downarrow}}\vert\hat{I}_{\pi^{0}}\sigma_{z}\vert{\Xi_{bc}^{\prime+}{\downarrow}}\rangle$   &$0$   
&${}_{^{2}\rho}\langle{\Xi_{bc}^{+}{\downarrow}}\vert\hat{I}_{\pi^{0}}\sigma_{z}\vert{\Xi_{bc}^{\prime+}{\downarrow}}\rangle$   &$0$   
&${}_{^{4}\rho}\langle{\Xi_{bc}^{+}{\downarrow}}\vert\hat{I}_{\pi^{0}}\sigma_{z}\vert{\Xi_{bc}^{\prime+}{\downarrow}}\rangle$   &$0$\\
$\langle{\Xi_{bc}^{\prime+}{\downarrow}}\vert\hat{I}_{\pi^{0}}\sigma_{z}\vert{\Xi_{bc}^{+}{\downarrow}}\rangle$   &$0$   
&${}_{^{2}\lambda}\langle{\Xi_{bc}^{\prime+}{\downarrow}}\vert\hat{I}_{\pi^{0}}\sigma_{z}\vert{\Xi_{bc}^{+}{\downarrow}}\rangle$   &$0$   
&${}_{^{4}\lambda}\langle{\Xi_{bc}^{\prime+}{\downarrow}}\vert\hat{I}_{\pi^{0}}\sigma_{z}\vert{\Xi_{bc}^{+}{\downarrow}}\rangle$   &$0$   
&${}_{^{2}\rho}\langle{\Xi_{bc}^{\prime+}{\downarrow}}\vert\hat{I}_{\pi^{0}}\sigma_{z}\vert{\Xi_{bc}^{+}{\downarrow}}\rangle$   &$0$\\
$\langle{\Xi_{bc}^{\prime+}{\downarrow}}\vert\hat{I}_{\pi^{0}}\sigma_{z}\vert{\Xi_{bc}^{\prime+}{\downarrow}}\rangle$   &$\frac{1}{3\sqrt{2}}$   
&${}_{^{2}\lambda}\langle{\Xi_{bc}^{\prime+}{\downarrow}}\vert\hat{I}_{\pi^{0}}\sigma_{z}\vert{\Xi_{bc}^{\prime+}{\downarrow}}\rangle$   &$\frac{1}{3\sqrt{2}}$   
&${}_{^{4}\lambda}\langle{\Xi_{bc}^{\prime+}{\downarrow}}\vert\hat{I}_{\pi^{0}}\sigma_{z}\vert{\Xi_{bc}^{\prime+}{\downarrow}}\rangle$   &$-\frac{2}{3}$   
&${}_{^{2}\rho}\langle{\Xi_{bc}^{\prime+}{\downarrow}}\vert\hat{I}_{\pi^{0}}\sigma_{z}\vert{\Xi_{bc}^{\prime+}{\downarrow}}\rangle$   &$0$\\
$\langle{\Xi_{bc}^{+}{\downarrow}}\vert\hat{I}_{\pi^{-}}\sigma_{z}\vert{\Xi_{bc}^{0}{\downarrow}}\rangle$   &$-1$   
&${}_{^{2}\lambda}\langle{\Xi_{bc}^{+}{\downarrow}}\vert\hat{I}_{\pi^{-}}\sigma_{z}\vert{\Xi_{bc}^{0}{\downarrow}}\rangle$   &$-1$   
&${}_{^{2}\rho}\langle{\Xi_{bc}^{+}{\downarrow}}\vert\hat{I}_{\pi^{-}}\sigma_{z}\vert{\Xi_{bc}^{0}{\downarrow}}\rangle$   &$0$   
&${}_{^{4}\rho}\langle{\Xi_{bc}^{+}{\downarrow}}\vert\hat{I}_{\pi^{-}}\sigma_{z}\vert{\Xi_{bc}^{0}{\downarrow}}\rangle$   &$0$\\
$\langle{\Xi_{bc}^{+}{\downarrow}}\vert\hat{I}_{\pi^{-}}\sigma_{z}\vert{\Xi_{bc}^{\prime0}{\downarrow}}\rangle$   &$0$   
&${}_{^{2}\lambda}\langle{\Xi_{bc}^{+}{\downarrow}}\vert\hat{I}_{\pi^{-}}\sigma_{z}\vert{\Xi_{bc}^{\prime0}{\downarrow}}\rangle$   &$0$   
&${}_{^{2}\rho}\langle{\Xi_{bc}^{+}{\downarrow}}\vert\hat{I}_{\pi^{-}}\sigma_{z}\vert{\Xi_{bc}^{\prime0}{\downarrow}}\rangle$   &$0$   
&${}_{^{4}\rho}\langle{\Xi_{bc}^{+}{\downarrow}}\vert\hat{I}_{\pi^{-}}\sigma_{z}\vert{\Xi_{bc}^{\prime0}{\downarrow}}\rangle$   &$0$\\
$\langle{\Xi_{bc}^{\prime+}{\downarrow}}\vert\hat{I}_{\pi^{-}}\sigma_{z}\vert{\Xi_{bc}^{0}{\downarrow}}\rangle$   &$0$   
&${}_{^{2}\lambda}\langle{\Xi_{bc}^{\prime+}{\downarrow}}\vert\hat{I}_{\pi^{-}}\sigma_{z}\vert{\Xi_{bc}^{0}{\downarrow}}\rangle$   &$0$   
&${}_{^{4}\lambda}\langle{\Xi_{bc}^{\prime+}{\downarrow}}\vert\hat{I}_{\pi^{-}}\sigma_{z}\vert{\Xi_{bc}^{0}{\downarrow}}\rangle$   &$0$   
&${}_{^{2}\rho}\langle{\Xi_{bc}^{\prime+}{\downarrow}}\vert\hat{I}_{\pi^{-}}\sigma_{z}\vert{\Xi_{bc}^{0}{\downarrow}}\rangle$   &$0$\\
$\langle{\Xi_{bc}^{\prime+}{\downarrow}}\vert\hat{I}_{\pi^{-}}\sigma_{z}\vert{\Xi_{bc}^{\prime0}{\downarrow}}\rangle$   &$\frac{1}{3}$   
&${}_{^{2}\lambda}\langle{\Xi_{bc}^{\prime+}{\downarrow}}\vert\hat{I}_{\pi^{-}}\sigma_{z}\vert{\Xi_{bc}^{\prime0}{\downarrow}}\rangle$   &$\frac{1}{3}$   
&${}_{^{4}\lambda}\langle{\Xi_{bc}^{\prime+}{\downarrow}}\vert\hat{I}_{\pi^{-}}\sigma_{z}\vert{\Xi_{bc}^{\prime0}{\downarrow}}\rangle$   &$-\frac{2\sqrt{2}}{3}$   
&${}_{^{2}\rho}\langle{\Xi_{bc}^{\prime+}{\downarrow}}\vert\hat{I}_{\pi^{-}}\sigma_{z}\vert{\Xi_{bc}^{\prime0}{\downarrow}}\rangle$   &$0$\\
$\langle{\Xi_{bc}^{+}{\downarrow}}\vert\hat{I}_{K^{-}}\sigma_{z}\vert{\Omega_{bc}^{0}{\downarrow}}\rangle$   &$-1$   
&${}_{^{2}\lambda}\langle{\Xi_{bc}^{+}{\downarrow}}\vert\hat{I}_{K^{-}}\sigma_{z}\vert{\Omega_{bc}^{0}{\downarrow}}\rangle$   &$-1$   
&${}_{^{2}\rho}\langle{\Xi_{bc}^{+}{\downarrow}}\vert\hat{I}_{K^{-}}\sigma_{z}\vert{\Omega_{bc}^{0}{\downarrow}}\rangle$   &$0$   
&${}_{^{4}\rho}\langle{\Xi_{bc}^{+}{\downarrow}}\vert\hat{I}_{K^{-}}\sigma_{z}\vert{\Omega_{bc}^{0}{\downarrow}}\rangle$   &$0$\\
$\langle{\Xi_{bc}^{+}{\downarrow}}\vert\hat{I}_{K^{-}}\sigma_{z}\vert{\Omega_{bc}^{\prime0}{\downarrow}}\rangle$   &$0$   
&${}_{^{2}\lambda}\langle{\Xi_{bc}^{+}{\downarrow}}\vert\hat{I}_{K^{-}}\sigma_{z}\vert{\Omega_{bc}^{\prime0}{\downarrow}}\rangle$   &$0$   
&${}_{^{2}\rho}\langle{\Xi_{bc}^{+}{\downarrow}}\vert\hat{I}_{K^{-}}\sigma_{z}\vert{\Omega_{bc}^{\prime0}{\downarrow}}\rangle$   &$0$   
&${}_{^{4}\rho}\langle{\Xi_{bc}^{+}{\downarrow}}\vert\hat{I}_{K^{-}}\sigma_{z}\vert{\Omega_{bc}^{\prime0}{\downarrow}}\rangle$   &$0$\\
$\langle{\Xi_{bc}^{\prime+}{\downarrow}}\vert\hat{I}_{K^{-}}\sigma_{z}\vert{\Omega_{bc}^{0}{\downarrow}}\rangle$   &$0$   
&${}_{^{2}\lambda}\langle{\Xi_{bc}^{\prime+}{\downarrow}}\vert\hat{I}_{K^{-}}\sigma_{z}\vert{\Omega_{bc}^{0}{\downarrow}}\rangle$   &$0$   
&${}_{^{4}\lambda}\langle{\Xi_{bc}^{\prime+}{\downarrow}}\vert\hat{I}_{K^{-}}\sigma_{z}\vert{\Omega_{bc}^{0}{\downarrow}}\rangle$   &$0$   
&${}_{^{2}\rho}\langle{\Xi_{bc}^{\prime+}{\downarrow}}\vert\hat{I}_{K^{-}}\sigma_{z}\vert{\Omega_{bc}^{0}{\downarrow}}\rangle$   &$0$\\
$\langle{\Xi_{bc}^{\prime+}{\downarrow}}\vert\hat{I}_{K^{-}}\sigma_{z}\vert{\Omega_{bc}^{\prime0}{\downarrow}}\rangle$   &$\frac{1}{3}$   
&${}_{^{2}\lambda}\langle{\Xi_{bc}^{\prime+}{\downarrow}}\vert\hat{I}_{K^{-}}\sigma_{z}\vert{\Omega_{bc}^{\prime0}{\downarrow}}\rangle$   &$\frac{1}{3}$   
&${}_{^{4}\lambda}\langle{\Xi_{bc}^{\prime+}{\downarrow}}\vert\hat{I}_{K^{-}}\sigma_{z}\vert{\Omega_{bc}^{\prime0}{\downarrow}}\rangle$   &$-\frac{2\sqrt{2}}{3}$   
&${}_{^{2}\rho}\langle{\Xi_{bc}^{\prime+}{\downarrow}}\vert\hat{I}_{K^{-}}\sigma_{z}\vert{\Omega_{bc}^{\prime0}{\downarrow}}\rangle$   &$0$\\
\bottomrule[0.5pt]
\bottomrule[1pt]
\end{tabular*}
\end{table*}

The spin-flavor matrix elements involved in Eqs.~(\ref{eq:amplitudes2}-\ref{eq:gA}) are evaluated using the baryon spin-flavor wave functions, with the calculation details and numerical results are presented in Appendix~\ref{app02}.

Analogously, the concrete expression for the pole contribution in Eq.~\eqref{eq:amplitudes22} can be obtained. Combining the above results, the $W$-exchange amplitudes satisfy
\begin{equation}
\begin{split}
\mathcal{M}_{\text{PC}}^{-1/2,-1/2}=&-\mathcal{M}_{\text{PC}}^{1/2,1/2},\\
\mathcal{M}_{\text{PV}}^{-1/2,-1/2}=&\mathcal{M}_{\text{PV}}^{1/2,1/2},\\
\mathcal{M}_{\text{PV},\text{PC}}^{-1/2,1/2}=&\mathcal{M}_{\text{PV},\text{PC}}^{1/2,-1/2}=0.
\label{eq:relation2}
\end{split}
\end{equation}

\section{Hadron spectra and wave functions}
\label{sec3}

In this section, we determine the masses and spatial wave functions of double-heavy baryons involved in the nonleptonic decay amplitudes. The relevant hadrons include the initial bottom-charmed baryons, the final double-charmed baryons, as well as the intermediate ground and low-lying baryon states with $J^{P}=1/2^{\pm}$. To describe all the concerned baryons within a consistent theoretical framework, we employ a nonrelativistic constituent-quark Hamiltonian
\begin{equation}
\mathcal{H}=\sum_{i}\Big{(}m_{i}+\frac{p_{i}^{2}}{2m_{i}}\Big{)}-T_{\text{c.m.}}+\sum_{i<j}\mathcal{V}_{ij}+\mathcal{V}_{3b},
\label{eq:potential}
\end{equation}
which is introduced by Ref.~\cite{Chen:2026wxd}. Here, $m_{i}$ and $p_{i}$ are mass and momentum of the $i$th (anti)quark, respectively, and $T_{\text{c.m.}}$ is the center-of-mass kinematic energy. Besides, $V_{ij}$ represents nonrelativistic quark-(anti)quark interaction, while $V_{3b}$ denotes a phenomenological three-body interaction.

The nonrelativistic quark-(anti)quark interaction $V_{ij}$ is decomposed as
\begin{equation}
\mathcal{V}_{ij}=-\frac{3}{16}\boldsymbol{\lambda}_{i}^{c}\cdot\boldsymbol{\lambda}_{j}^{c}\big{(}\mathcal{V}_{\text{cen}}+\mathcal{V}_{\text{so}}+\mathcal{V}_{\text{ts}}\big{)},
\label{eq:Vij}
\end{equation}
where $\boldsymbol{\lambda}_{i}^{c}$ represent the color Gell-Mann matrices, and $\langle\boldsymbol{\lambda}_{i}^{c}\cdot\boldsymbol{\lambda}_{j}^{c}\rangle=-8/3$ for a $qq$ pair in the color-antitriplet configuration. In Eq.~\eqref{eq:Vij}, the central, spin-orbit, and tensor potentials take the following explicit forms~\cite{Chen:2026wxd}
\begin{equation}
V_{\text{cen}}=-\frac{4\alpha_{s}}{3r}+{\uplambda}{r}-\Lambda+\frac{32\pi\alpha_{s}g_{ss}}{9m_im_j}\delta^{(3)}(\pmb{r})\pmb{S}_i\cdot\pmb{S}_j,
\label{eq:Vcen}
\end{equation}
\begin{equation}
\begin{split}
V_{\text{so}}=&\pmb{L}\cdot(\pmb{S}_i+\pmb{S}_j)
\bigg{[}g_{\text{ls},\alpha}\bigg{(}\frac{1}{m_{i}^{2}}+\frac{1}{m_{j}^{2}}+\frac{4}{m_{i}m_{j}}\bigg{)}\frac{\alpha_{s}}{3r^3}\\
&-g_{\text{ls},\uplambda}\bigg{(}\frac{1}{m_{i}^{2}}+\frac{1}{m_{j}^{2}}\bigg{)}\frac{\uplambda}{4r}\bigg{]}\\
&+\pmb{L}\cdot(\pmb{S}_i-\pmb{S}_j)\bigg{(}\frac{1}{m_i^2}-\frac{1}{m_j^2}\bigg{)}\bigg{[}g_{\text{ls},\alpha}\frac{\alpha_{s}}{3r^3}-g_{\text{ls},\uplambda}\frac{\uplambda}{4r}\bigg{]},
\label{eq:Vso}
\end{split}
\end{equation}
\begin{equation}
V_{\text{ts}}=\frac{4\alpha_{s}g_{\text{tensor}}}{3m_{i}m_{j}r^3}\bigg{[}\frac{3(\pmb{S}_i\cdot\pmb{r})(\pmb{S}_j\cdot\pmb{r})}{r^2}-\pmb{S}_i\cdot\pmb{S}_j\bigg{]}.
\label{eq:Vts}
\end{equation}
In the nonrelativistic potentials~(\ref{eq:Vcen}-\ref{eq:Vts}), the $\delta^{(3)}(\pmb{r})$ and $1/r^{3}$ operators are short-range artifacts of the nonrelativistic reduction and are regularized as
\begin{equation}
\begin{split}
\delta^{(3)}(\pmb{r})\to&\frac{\exp(-r^{2}/r_{0}^{2})}{\pi^{3/2}r_{0}^{3}},\\
\frac{1}{r^{3}}\to&\frac{1-\exp(-r^{2}/r_{0}^{2})}{r^{3}}
\end{split}
\end{equation}
with
\begin{equation}
r_{0}(m_{i},m_{j})=A\bigg{(}\frac{2m_{i}m_{j}}{m_{i}+m_{j}}\bigg{)}^{-B}.
\end{equation}

In addition to the quark-(anti)quark interactions, a phenomenological three-body interaction
\begin{equation}
\mathcal{V}_{3b}=\frac{C_{3b}}{m_{1}m_{2}m_{3}},
\end{equation}
is taken into account for baryon systems, with $C_{3b}$ being the three-body coupling constant. Since this term is independent of the relative coordinates and spin degrees of freedom, it produces a flavor-dependent shift in the baryon masses without directly modifying the spatial wave functions or the level splittings within a given quark-flavor sector. Its contribution is suppressed for baryons containing heavy quarks owing to the inverse dependence on the constituent-quark masses.

These parameters can be constrained by the well-established meson and baryon spectra, thereby providing a spectroscopically constrained basis for calculating the hadron spatial wave functions entering the decay amplitudes. The values of these parameters are summarized in Table~\ref{tab:PotentialParameters}. In addition, the constituent-quark masses are adopted as $m_{u,d}=0.3637~\text{GeV}$, $m_{s}=0.6297~\text{GeV}$, $m_{c}=1.8891~\text{GeV}$, and $m_{b}=5.2610~\text{GeV}$~\cite{Chen:2026wxd}. It should be noted that, throughout the calculations of the masses and spatial wave functions of the mesons and baryons considered in this work, isospin symmetry is assumed by taking identical masses for the constituent quarks $u$ and $d$. Consequently, the charged and neutral members of the same isospin multiplet have identical calculated masses and spatial wave functions. The small mass splittings arising primarily from the $u-d$ quark mass difference and electromagnetic effects are therefore neglected in the present calculations.

\begin{table}[htbp]\centering
\caption{Parameters of the nonrelativistic quark potential model adopted from Ref.~\cite{Chen:2026wxd}.}
\label{tab:PotentialParameters}
\renewcommand\arraystretch{1.15}
\begin{tabular*}{76mm}{c@{\extracolsep{\fill}}ccc}
\toprule[1pt]
\toprule[0.5pt]
Parameter                      &Value      &Parameter                   &Value\\
\midrule[0.5pt]
$\alpha_{s}$                   &$0.3625$   &$g_{ss}$                    &$3.3478$\\
$\uplambda~[\text{GeV}^{2}]$   &$0.1872$   &$\Lambda~[\text{GeV}]$      &$0.9677$\\
$A~[\text{GeV}^{B-1}]$         &$1.3411$   &$B$                         &$0.2667$\\
$g_{\text{ls},\alpha}$         &$2.1730$   &$g_{\text{ls},\uplambda}$   &$0.9229$\\
$g_{\text{tensor}}$            &$2.1552$   &$C_{3b}~[\text{GeV}^{4}]$   &$-3.5154\times10^{-3}$\\
\bottomrule[0.5pt]
\bottomrule[1pt]
\end{tabular*}
\end{table}

With the nonrelativistic Hamiltonian $\mathcal{H}$ specified above, the masses and spatial wave functions of baryons can be obtained by solving the three-body Schr\"{o}dinger equations
\begin{equation}
\mathcal{H}\vert\Psi_{J,J_{z}}\rangle=E\vert\Psi_{J,J_{z}}\rangle,
\label{eq:Schrodinger}
\end{equation}
in which $E$ is the hadron mass, and $\Psi_{J,J_{z}}$ denotes the corresponding hadron wave function. For a baryon system, the total wave function is constructed as a combination of color, spin, spatial, and flavor terms
\begin{equation}
\begin{split}
\Psi_{J,J_{z}}=\chi^{\text{color}}\Big{[}\big{[}[s_{q_{1}}s_{q_{2}}]_{S_{\rho}}s_{q_{3}}\big{]}_{S,S_{z}}\psi_{L,L_{z}}^{\text{spatial}}(\pmb{r}_{\rho},\pmb{r}_{\lambda})\Big{]}_{J,J_{z}}\psi^{\text{flavor}},
\label{eq:baryonPsi}
\end{split}
\end{equation}
where $\chi^{\text{color}}=(rgb-rbg+gbr-grb+brg-bgr)/\sqrt{6}$.

\begin{figure}[htbp]\centering
  \includegraphics[width=60mm]{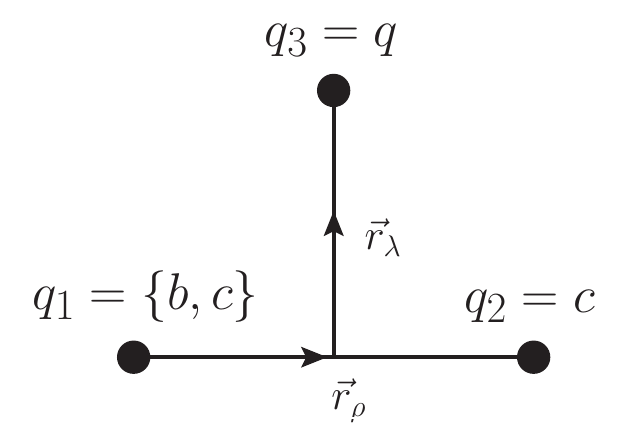}\\
  \caption{Schematic illustration of the Jacobi coordinates $\pmb{r}_{\rho}$ and $\pmb{r}_{\lambda}$ for bottom-charmed and double-charmed baryons.}
  \label{fig:Jacobi}
\end{figure}

The internal motion of the three-quark system is conveniently described by the Jacobi coordinates $\pmb{r}_{\rho}$ and $\pmb{r}_{\lambda}$ (as shown in Fig.~\ref{fig:Jacobi}), defined as
\begin{equation}
\begin{split}
\pmb{r}_{\rho}=&\pmb{r}_{2}-\pmb{r}_{1},\\
\pmb{r}_{\lambda}=&\pmb{r}_{3}-\frac{m_{1}\pmb{r}_{1}+m_{2}\pmb{r}_{2}}{m_{1}+m_{2}}.
\end{split}
\end{equation}
For the bottom-charmed baryon, we choose $(q_{1}q_{2}q_{3})=(bcq)$, while for the double-charmed baryon, we choose $(q_{1}q_{2}q_{3})=(ccq)$, with $q=u,d,s$.

According to Fig.~\ref{fig:Jacobi}, the spatial part of charmed baryon wave function can be constructed by coupling the $\rho$ and $\lambda$-modes,
\begin{equation}
\begin{split}
\psi_{L,L_{z}}^{\text{spatial}}(\pmb{r}_{\rho},\pmb{r}_{\lambda})=
&\sum_{m_{\rho},m_{\lambda}}\langle{l_{\rho},m_{\rho};l_{\lambda},m_{\lambda}}\vert{L,L_{z}}\rangle\\
&\times\psi_{l_{\rho},m_{\rho}}(\pmb{r}_{\rho})\psi_{l_{\lambda},m_{\lambda}}(\pmb{r}_{\lambda}),
\label{eq:wavefunction2}
\end{split}
\end{equation}
where $L_{z}=m_{\rho}+m_{\lambda}$ for nonvanishing Clebsch-Gordan coefficients. Within the Gaussian Expansion Method, the spatial wave functions $\psi_{l_{\rho},m_{\rho}}$ and $\psi_{l_{\lambda},m_{\lambda}}$ are expanded in terms of infinitesimally-shift Gaussian basis functions~\cite{Hiyama:2003cu,Hiyama:2018ivm},
\begin{equation}
\begin{split}
\psi_{l,m}(\pmb{r})=&\sum_{n}c_{n}\psi_{nlm}^{G}(\pmb{r}),\\
\psi_{nlm}^{G}(\pmb{r})=&\psi^{G}_{nl}(r)Y_{lm}(\pmb{\hat{r}})\\
=&\sqrt{\frac{2^{l+2}(2\nu_{n})^{l+3/2}}{\sqrt{\pi}(2l+1)!!}}\lim_{\varepsilon\rightarrow0}
\frac{1}{(\nu_{n}\varepsilon)^l}\sum_{k=1}^{k_{\text{max}}}C_{lm,k}e^{-\nu_{n}\big{(}\pmb{r}-\varepsilon\pmb{D}_{lm,k}\big{)}^2}.
\label{eq:ISG}
\end{split}
\end{equation}
The Gaussian range parameters are chosen according to a geometric progression,
\begin{equation}
\begin{split}
\nu_{n}=&1/r^2_{n},\\
r_{n}=&r_{\text{min}}~a^{n-1}
\end{split}
\end{equation}
with
\begin{equation}
a=\big{(}{r_{\text{max}}}/{r_{\text{min}}}\big{)}^{1/(n_{\text{max}}-1)}.
\end{equation}
In the numerical calculations, the Gaussian range parameters for the $\rho$-mode are set to $(r_{\rho_{\text{min}}},r_{\rho_{\text{max}}},n_{\rho_{\text{max}}})=(0.2~\text{fm},2.0~\text{fm},6)$, and the same set of parameters is adopted for the $\lambda$-mode. These parameters enable the Gaussian basis to effectively describe both the short- and long-distance components of the baryon wave functions. Besides, the corresponding momentum-space Gaussian basis can be obtained from Eq.~\eqref{eq:ISG} through the replacements $\pmb{r}\to\pmb{k}$ and $\nu_{n}\to1/(4\nu_{n})$ in numerical calculations.

With the Gaussian basis expansions, the Schr\"{o}dinger equations in Eq.~\eqref{eq:Schrodinger} for the baryon system can be solved using the variational method. The resulting eigenvalues and eigenvectors determine the corresponding masses and spatial wave functions, respectively. The details of the variational calculations are not presented here. Our calculated masses of the low-lying double-charmed and bottom-charmed baryons are summarized in Table~\ref{tab:massbaryons}, together with the results of Ref.~\cite{Chen:2026wxd} and the available experimental measurements. Our results are generally consistent with experimental values and those obtained in Ref.~\cite{Chen:2026wxd}.

\begin{table*}[htbp]\centering
\caption{Theoretical masses of the low-lying double-charmed and bottom-charmed baryons with $J^{P}=1/2^{\pm}$, in comparison with available experimental values. Physics states are labeled using the predicted theoretical masses, unless the experimental values have been measured. $nL$ denotes the nominal spectroscopic assignment. In addition, it should be noted that the physical $P$-wave states include mixing between the $\rho$- and $\lambda$-mode excitations.}
\label{tab:massbaryons}
\renewcommand\arraystretch{1.05}
\begin{tabular*}{150mm}{l@{\extracolsep{\fill}}ccccc}
\toprule[1pt]
\toprule[0.5pt]
\multirow{2}*{Physical state}   &\multirow{2}*{$J^{P}$}   &\multirow{2}*{$nL$}   &This work   &Chen \textit{et al.}~\cite{Chen:2026wxd}  &Experiment\\
&   &   &$[\text{MeV}]$   &$[\text{MeV}]$   &$[\text{MeV}]$\\
\midrule[0.5pt]
\specialrule{0em}{1pt}{1pt}
\multicolumn{6}{l}{{\normalsize $double-charmed~baryons$}}\\
\specialrule{0em}{1pt}{1pt}
\quad$\Xi_{cc}(3621)$   &$1/2^{+}$   &$1S$   &$3616$   &$3612$   &$3621$~\cite{LHCb:2019epo}\\
\quad$\Xi_{cc}(4080)$   &$1/2^{+}$   &$2S$   &$4080$   &   &$$\\
\quad$\Xi_{cc}(3951)$   &$1/2^{-}$   &$1P$   &$3951$   &$3946$   &$$\\
\quad$\Xi_{cc}(4074)$   &$1/2^{-}$   &$1P$   &$4074$   &$4072$   &$$\\
\quad$\Xi_{cc}(4109)$   &$1/2^{-}$   &$1P$   &$4109$   &$4106$   &$$\\
\quad$\Omega_{cc}(3726)$   &$1/2^{+}$   &$1S$   &$3732$   &$3728$   &$3726$~\cite{LHCb:2026lnj}\\
\quad$\Omega_{cc}(4214)$   &$1/2^{+}$   &$2S$   &$4214$   &   &$$\\
\quad$\Omega_{cc}(4064)$   &$1/2^{-}$   &$1P$   &$4064$   &$4059$   &$$\\
\quad$\Omega_{cc}(4136)$   &$1/2^{-}$   &$1P$   &$4136$   &$4132$   &$$\\
\quad$\Omega_{cc}(4162)$   &$1/2^{-}$   &$1P$   &$4162$   &$4159$   &$$\\
\specialrule{0em}{1pt}{1pt}
\multicolumn{6}{l}{{\normalsize $bottom-charmed~baryons$}}\\
\specialrule{0em}{1pt}{1pt}
\quad$\Xi_{bc}(6908)$   &$1/2^{+}$   &$1S$   &$6908$   &$6897$   &$$\\
\quad$\Xi_{bc}(6947)$   &$1/2^{+}$   &$1S$   &$6947$   &$6944$   &$$\\
\quad$\Xi_{bc}(7340)$   &$1/2^{+}$   &$2S$   &$7340$   &   &$$\\
\quad$\Xi_{bc}(7363)$   &$1/2^{+}$   &$2S$   &$7363$   &   &$$\\
\quad$\Xi_{bc}(7169)$   &$1/2^{-}$   &$1P$   &$7169$   &$7156$   &$$\\
\quad$\Xi_{bc}(7220)$   &$1/2^{-}$   &$1P$   &$7220$   &$7213$   &$$\\
\quad$\Xi_{bc}(7224)$   &$1/2^{-}$   &$1P$   &$7224$   &$7217$   &$$\\
\quad$\Xi_{bc}(7362)$   &$1/2^{-}$   &$1P$   &$7362$   &$7358$   &$$\\
\quad$\Xi_{bc}(7403)$   &$1/2^{-}$   &$1P$   &$7403$   &$7394$   &$$\\
\quad$\Xi_{bc}(7429)$   &$1/2^{-}$   &$1P$   &$7429$   &$7426$   &$$\\
\quad$\Omega_{bc}(7011)$   &$1/2^{+}$   &$1S$   &$7011$   &$6999$   &$$\\
\quad$\Omega_{bc}(7044)$   &$1/2^{+}$   &$1S$   &$7044$   &$7040$   &$$\\
\quad$\Omega_{bc}(7461)$   &$1/2^{+}$   &$2S$   &$7461$   &$$   &$$\\
\quad$\Omega_{bc}(7480)$   &$1/2^{+}$   &$2S$   &$7480$   &$$   &$$\\
\quad$\Omega_{bc}(7284)$   &$1/2^{-}$   &$1P$   &$7284$   &$7269$   &$$\\
\quad$\Omega_{bc}(7324)$   &$1/2^{-}$   &$1P$   &$7324$   &$7317$   &$$\\
\quad$\Omega_{bc}(7327)$   &$1/2^{-}$   &$1P$   &$7327$   &$7319$   &$$\\
\quad$\Omega_{bc}(7411)$   &$1/2^{-}$   &$1P$   &$7411$   &$7402$   &$$\\
\quad$\Omega_{bc}(7434)$   &$1/2^{-}$   &$1P$   &$7434$   &$7430$   &$$\\
\quad$\Omega_{bc}(7442)$   &$1/2^{-}$   &$1P$   &$7442$   &$7436$   &$$\\
\bottomrule[0.5pt]
\bottomrule[1pt]
\end{tabular*}
\end{table*}

In the following, we briefly discuss the configuration mixing of the physical states in our calculation. For the $S$-wave bottom-charmed baryons, the two $nS$ states can mix due to the different spin configurations of the $bc$ quark pair. Taking the $\Xi_{bc}(1S)$ states as an example, the physical states can be expressed as linear combinations of the unmixed basis states,
\begin{equation}
\left(\begin{array}{c}
\vert\Xi_{bc}(6908)\rangle\\
\vert\Xi_{bc}(6947)\rangle\\
\end{array}\right)
=\mathcal{C}_{2\times2}
\left(\begin{array}{c}
\vert\Xi_{bc}(1S)\rangle\\
\vert\Xi_{bc}^{\prime}(1S)\rangle\\
\end{array}\right),
\end{equation}
where $\mathcal{C}_{2\times2}$ is the corresponding $2\times2$ mixing matrix. The unmixed states $\Xi_{bc}$ and $\Xi_{bc}^{\prime}$ correspond to the $bc$ quark pair with spin $S_{bc}=0$ and $S_{bc}=1$, respectively. For the $P$-wave baryons with $J^{P}=1/2^{-}$, the configuration mixing becomes more involved, as both the spin configurations and the $\lambda$- and $\rho$-mode excitations contribute. In the double-charmed sector, taking the $\Xi_{cc}(1P)$ states as an example, the three physical states $\Xi_{cc}(3951)$, $\Xi_{cc}(4074)$ and $\Xi_{cc}(4109)$ arise from the mixing of three basis configurations, as expressed by
\begin{equation}
\left(\begin{array}{c}
\vert\Xi_{cc}(3951)\rangle\\
\vert\Xi_{cc}(4074)\rangle\\
\vert\Xi_{cc}(4109)\rangle\\
\end{array}\right)
=\mathcal{C}_{3\times3}
\left(\begin{array}{c}
\vert\Xi_{cc}(1^{2}P_{\lambda})\rangle\\
\vert\Xi_{cc}(1^{4}P_{\lambda})\rangle\\
\vert\Xi_{cc}(1^{2}P_{\rho})\rangle\\
\end{array}\right),
\end{equation}
where $\mathcal{C}_{3\times3}$ is the corresponding $3\times3$ mixing matrix, and the basis states are labeled as $\Xi_{cc}(1^{2S+1}P_{\lambda,\rho})$ with $S$ being the total spin, and the subscripts $\lambda$ and $\rho$ specifying the two orbital excitation modes. In contrast, in the bottom-charmed sector, taking the $\Xi_{bc}(1P)$ states as an example, the six physical states, namely $\Xi_{bc}(7169)$, $\Xi_{bc}(7220)$, $\Xi_{bc}(7224)$, $\Xi_{bc}(7362)$, $\Xi_{bc}(7403)$ and $\Xi_{bc}(7429)$, are expressed as linear combinations of six basis configurations:
\begin{equation}
\left(\begin{array}{c}
\vert\Xi_{bc}(7169)\rangle\\
\vert\Xi_{bc}(7220)\rangle\\
\vert\Xi_{bc}(7224)\rangle\\
\vert\Xi_{bc}(7362)\rangle\\
\vert\Xi_{bc}(7403)\rangle\\
\vert\Xi_{bc}(7429)\rangle\\
\end{array}\right)
=\mathcal{C}_{6\times6}
\left(\begin{array}{c}
\vert\Xi_{bc}(1^{2}P_{\lambda})\rangle\\
\vert\Xi_{bc}(1^{2}P_{\rho})\rangle\\
\vert\Xi_{bc}(1^{4}P_{\rho})\rangle\\
\vert\Xi_{bc}^{\prime}(1^{2}P_{\lambda})\rangle\\
\vert\Xi_{bc}^{\prime}(1^{4}P_{\lambda})\rangle\\
\vert\Xi_{bc}^{\prime}(1^{2}P_{\rho})\rangle\\
\end{array}\right),
\end{equation}
where $\mathcal{C}_{6\times6}$ represents the corresponding $6\times6$ mixing matrix.

\section{Numerical results and Discussion}
\label{sec4}

\subsection{Decay amplitudes in the NRQM}
\label{sec4.1}

Taking the obtained spatial wave functions of relevant bottom-charmed and double-charmed baryons into decay amplitudes (\ref{eq:Tamplitude}-\ref{eq:Cprimamplitude}) and (\ref{eq:amplitudes21}-\ref{eq:amplitudes22}), we calculate the decay amplitudes for the five decay channels considered, \textit{i.e.,} $\Xi_{bc}^{+}\to\Xi_{cc}^{++}\pi^{-}$, $\Xi_{bc}^{+}\to\Xi_{cc}^{+}\pi^{0}$, $\Xi_{bc}^{0}\to\Xi_{cc}^{+}\pi^{-}$, $\Omega_{bc}^{0}\to\Omega_{cc}^{+}\pi^{-}$, and $\Omega_{bc}^{0}\to\Xi_{cc}^{+}K^{-}$. All five channels proceed through $b\to{c}\bar{u}d$ and carry same CKM factor $V_{cb}V_{ud}^{*}$. In our numerical calculations, we adopt the theoretically predicted baryon masses unless experimental values are available. Our results of the $W$-emission and $W$-exchange contributions to the PC and PV amplitudes $\mathcal{M}_{\text{PC},\text{PV}}^{-1/2,-1/2}$ are presented in Table~\ref{tab:DecayAmplitudes}.

\begin{table*}[htbp]\centering
\caption{Contributions to the PC and PV amplitudes $\mathcal{M}_{\text{PC},\text{PV}}^{-1/2,-1/2}$ in units of $10^{-5}G_{F}~\text{GeV}^{3/2}$. The $\Xi_{cc}^{+}$ and $\Xi_{bc}^{+}$ poles correspond to the $E$ and $E^{\prime}$ diagrams, respectively.}
\label{tab:DecayAmplitudes}
\renewcommand\arraystretch{1.05}
\begin{tabular*}{150mm}{l@{\extracolsep{\fill}}llll}
\toprule[1pt]
\toprule[0.5pt]
\specialrule{0em}{1pt}{1pt}
&\multicolumn{2}{c}{{\normalsize $\mathcal{M}_{\text{PC}}^{-1/2,-1/2}$}}  &\multicolumn{2}{c}{{\normalsize $\mathcal{M}_{\text{PV}}^{-1/2,-1/2}$}}\\
\specialrule{0em}{1pt}{1pt}
\midrule[0.5pt]
\multirow{1}*{\shortstack{$\Xi_{bc}^{+}\to\Xi_{cc}^{++}\pi^{-}$}}   
&$T~\text{diagram}$                  &$16.897$     &$T~\text{diagram}$                  &$-4.689$\\
&$\Xi_{cc}^{+}(3621)-\text{pole}$    &$-0.060$     &$\Xi_{cc}^{+}(3951)-\text{pole}$    &$0.039$\\
&$\Xi_{cc}^{+}(4080)-\text{pole}$    &$-0.018$     &$\Xi_{cc}^{+}(4074)-\text{pole}$    &$0.004$\\
&                                    &             &$\Xi_{cc}^{+}(4109)-\text{pole}$    &$0.372$\\
&$\text{total}$                      &$16.819$     &$\text{total}$                      &$-4.274$\\
\specialrule{0em}{1pt}{1pt}
\midrule[0.5pt]
\specialrule{0em}{1pt}{1pt}
\multirow{1}*{\shortstack{$\Xi_{bc}^{+}\to\Xi_{cc}^{+}\pi^{0}$}}   
&$C^{\prime}~\text{diagram}$         &$-0.485$     &$C^{\prime}~\text{diagram}$         &$0.299$\\
&$\Xi_{bc}^{+}(6908)-\text{pole}$    &$0.022$      &$\Xi_{bc}^{+}(7169)-\text{pole}$    &$0.001$\\
&$\Xi_{bc}^{+}(6947)-\text{pole}$    &$0.079$      &$\Xi_{bc}^{+}(7220)-\text{pole}$    &$0.009$\\
&$\Xi_{bc}^{+}(7340)-\text{pole}$    &$0.004$      &$\Xi_{bc}^{+}(7224)-\text{pole}$    &$-0.002$\\
&$\Xi_{bc}^{+}(7363)-\text{pole}$    &$0.006$      &$\Xi_{bc}^{+}(7362)-\text{pole}$    &$0.001$\\
&$\Xi_{cc}^{+}(3621)-\text{pole}$    &$0.043$      &$\Xi_{bc}^{+}(7403)-\text{pole}$    &$0.189$\\
&$\Xi_{cc}^{+}(4080)-\text{pole}$    &$0.013$      &$\Xi_{bc}^{+}(7429)-\text{pole}$    &$0.047$\\
&                                    &             &$\Xi_{cc}^{+}(3951)-\text{pole}$    &$-0.027$\\
&                                    &             &$\Xi_{cc}^{+}(4074)-\text{pole}$    &$-0.003$\\
&                                    &             &$\Xi_{cc}^{+}(4109)-\text{pole}$    &$-0.263$\\
&$\text{total}$                      &$-0.318$     &$\text{total}$                      &$0.251$\\
\specialrule{0em}{1pt}{1pt}
\midrule[0.5pt]
\specialrule{0em}{1pt}{1pt}
\multirow{1}*{\shortstack{$\Xi_{bc}^{0}\to\Xi_{cc}^{+}\pi^{-}$}}   
&$T~\text{diagram}$                  &$16.897$     &$T~\text{diagram}$                  &$-4.689$\\
&$C^{\prime}~\text{diagram}$         &$-0.686$     &$C^{\prime}~\text{diagram}$         &$0.423$\\
&$\Xi_{bc}^{+}(6908)-\text{pole}$    &$0.031$      &$\Xi_{bc}^{+}(7169)-\text{pole}$    &$0.001$\\
&$\Xi_{bc}^{+}(6947)-\text{pole}$    &$0.111$      &$\Xi_{bc}^{+}(7220)-\text{pole}$    &$0.013$\\
&$\Xi_{bc}^{+}(7340)-\text{pole}$    &$0.005$      &$\Xi_{bc}^{+}(7224)-\text{pole}$    &$-0.003$\\
&$\Xi_{bc}^{+}(7363)-\text{pole}$    &$0.008$      &$\Xi_{bc}^{+}(7362)-\text{pole}$    &$0.001$\\
&                                    &             &$\Xi_{bc}^{+}(7403)-\text{pole}$    &$0.267$\\
&                                    &             &$\Xi_{bc}^{+}(7429)-\text{pole}$    &$0.066$\\
&$\text{total}$                      &$16.366$     &$\text{total}$                      &$-3.921$\\
\specialrule{0em}{1pt}{1pt}
\midrule[0.5pt]
\specialrule{0em}{1pt}{1pt}
\multirow{1}*{\shortstack{$\Omega_{bc}^{0}\to\Omega_{cc}^{+}\pi^{-}$}}   
&$T~\text{diagram}$                  &$17.040$     &$T~\text{diagram}$                  &$-4.728$\\
\specialrule{0em}{1pt}{1pt}
\midrule[0.5pt]
\specialrule{0em}{1pt}{1pt}
\multirow{1}*{\shortstack{$\Omega_{bc}^{0}\to\Xi_{cc}^{+}K^{-}$}}   
&$C^{\prime}~\text{diagram}$         &$3.068$      &$C^{\prime}~\text{diagram}$         &$-1.563$\\
&$\Xi_{bc}^{+}(6908)-\text{pole}$    &$-0.043$     &$\Xi_{bc}^{+}(7169)-\text{pole}$    &$-0.001$\\
&$\Xi_{bc}^{+}(6947)-\text{pole}$    &$-0.161$     &$\Xi_{bc}^{+}(7220)-\text{pole}$    &$-0.014$\\
&$\Xi_{bc}^{+}(7340)-\text{pole}$    &$-0.007$     &$\Xi_{bc}^{+}(7224)-\text{pole}$    &$0.002$\\
&$\Xi_{bc}^{+}(7363)-\text{pole}$    &$-0.012$     &$\Xi_{bc}^{+}(7362)-\text{pole}$    &$-0.002$\\
&                                    &             &$\Xi_{bc}^{+}(7403)-\text{pole}$    &$-0.335$\\
&                                    &             &$\Xi_{bc}^{+}(7429)-\text{pole}$    &$-0.080$\\
&$\text{total}$                      &$2.845$      &$\text{total}$                      &$-1.993$\\
\bottomrule[0.5pt]
\bottomrule[1pt]
\end{tabular*}
\end{table*}

The external $W$-emission ($T$) diagram dominates the three $\pi^{-}$ channels. In particular, the $T$-diagram amplitudes for the two $\Xi_{bc}\to\Xi_{cc}\pi^{-}$ decay channels are identical, as expected from isospin symmetry. Besides, the corresponding amplitudes for $\Omega_{bc}^{0}\to\Omega_{cc}^{+}\pi^{-}$, which proceeds solely through $T$ diagram, differ by less than $1\%$ in both parity channels.

The inner $W$-emission ($C^{\prime}$) diagram contributes to the decay channels $\Xi_{bc}^{+}\to\Xi_{cc}^{+}\pi^{0}$, $\Xi_{bc}^{0}\to\Xi_{cc}^{+}\pi^{-}$, and $\Omega_{bc}^{0}\to\Xi_{cc}^{+}K^{-}$. Compared with the $T$-diagram amplitudes, their contributions are generally smaller, owing to color suppression. We also note that the $C^{\prime}$-diagram amplitudes for $\Xi_{bc}^{+}\to\Xi_{cc}^{+}\pi^{0}$ and $\Xi_{bc}^{0}\to\Xi_{cc}^{+}\pi^{-}$ satisfy a simple isospin relation, \textit{i.e.,}
\begin{equation}
\mathcal{M}_{\text{PC},\text{PV}}^{C^{\prime}}(\Xi_{bc}^{+}\to\Xi_{cc}^{+}\pi^{0})=\frac{1}{\sqrt{2}}\mathcal{M}_{\text{PC},\text{PV}}^{C^{\prime}}(\Xi_{bc}^{0}\to\Xi_{cc}^{+}\pi^{-}),
\end{equation}
which follows from the isospin structure of the pion wave functions. The $C^{\prime}$-diagram amplitudes for $\Omega_{bc}^{0}\to\Xi_{cc}^{+}K^{-}$, however, are considerably larger than those for the two $\Xi_{bc}$ decay channels. This sizeable difference is attributed to the different spatial size parameters, $R_{\pi}$ and $R_{K}$, adopted for the pion and kaon wave functions in Eq.~\eqref{eq:mesonwavefunction}.

The nonfactorizable $W$-exchange ($E$ and $E^{\prime}$) contributions are of particular interest for understanding the underlying nonleptonic decay dynamics. With the pole model, the $E$ and $E^{\prime}$ diagrams involve intermediate double-charmed $\Xi_{cc}^{+}$ and bottom-charmed $\Xi_{bc}^{+}$ baryons, respectively. Specifically, the $\Xi_{bc}^{+}\to\Xi_{cc}^{++}\pi^{-}$ receives only $\Xi_{cc}^{+}$-pole contributions, $\Xi_{bc}^{0}\to\Xi_{cc}^{+}\pi^{-}$ and $\Omega_{bc}^{0}\to\Xi_{cc}^{+}K^{-}$ receive only $\Xi_{bc}^{+}$-pole contributions, while $\Xi_{bc}^{+}\to\Xi_{cc}^{+}\pi^{0}$ receives both $\Xi_{cc}^{+}$-pole and $\Xi_{bc}^{+}$-pole contributions. Our numerical results indicate that the $W$-exchange amplitudes are much smaller than the $T$-diagram amplitudes, but are comparable in magnitude to the $C^{\prime}$-diagram amplitudes. Consequently, the $W$-exchange contributions can significantly modify the total decay amplitudes in channels where the $C^{\prime}$ diagram dominates. Particularly for the $\Xi_{bc}^{+}\to\Xi_{cc}^{+}\pi^{0}$ channel, the $W$-exchange contributions interfere destructively with the $C^{\prime}$-diagram amplitudes in both the PC and PV components, leading to a reduction of the total amplitudes.

\subsection{Branching fractions and asymmetry parameters $\alpha$}
\label{sec4.2}

With the PC and PV amplitudes obtained above, the partial decay width can be evaluated by
\begin{equation}
\Gamma(\mathcal{B}_{i}{\to}\mathcal{B}_{f}P)=\frac{8\pi^{2}}{2J_{i}+1}\frac{kE_{f}E_{P}}{m_{i}}\sum_{s_{z}^{f},s_{z}^{i}}\Big{(}\vert\mathcal{M}_{\text{PC}}^{s_{z}^{f},s_{z}^{i}}\vert^{2}+\vert\mathcal{M}_{\text{PV}}^{s_{z}^{f},s_{z}^{i}}\vert^{2}\Big{)},
\label{eq:Br}
\end{equation}
where $m_{i}$ is the mass of initial particle $\mathcal{B}_{i}$, and $E_{f}$ and $E_{P}$ denote the energies of $\mathcal{B}_{f}$ and $P$, respectively. $J_{i}=1/2$ is the total spin of initial state $\mathcal{B}_{i}$, and the factor $1/(2J_{i}+1)$ comes from averaging over polarizations of the initial state.

The corresponding branching fractions can then be evaluated using $\mathcal{B}=\tau\Gamma/\hbar$. The lifetimes of double-charmed baryons have been evaluated in Refs.~\cite{Likhoded:1999yv,Kiselev:1999kh,Kiselev:2001fw,Karliner:2014gca,Berezhnoy:2018bde,Cheng:2019sxr,Yang:2022nps,Dulibic:2026atz,Cheng:2026mlv,Cheng:2026siq}. In our calculations, we adopt the lifetimes
\begin{equation}
\begin{split}
\tau(\Xi_{bc}^{+})=&0.367~\text{ps},\\
\tau(\Xi_{bc}^{0})=&0.100~\text{ps},\\
\tau(\Omega_{bc}^{0})=&0.229~\text{ps},
\end{split}
\end{equation}
as predicted by Cheng \textit{et al.} within the nonrelativistic quark model~\cite{Cheng:2026siq}.

It should be mentioned that the lifetimes of the ground-state bottom-charmed baryons are sensitive to the configuration mixing between the $S_{bc}=0$ and $S_{bc}=1$ states, owing to the interference between two spin configurations in the inclusive decay widths~\cite{Cheng:2026siq}. Following the convention of mixing angle adopted in Ref.~\cite{Cheng:2026siq}, we have
\begin{equation}
\begin{split}
\vert\Xi_{bc}(6908)\rangle=&\sin\phi_{\Xi}\vert\Xi_{bc}(1S)\rangle+\cos\phi_{\Xi}\vert\Xi_{bc}^{\prime}(1S)\rangle,\\
\vert\Omega_{bc}(7011)\rangle=&\sin\phi_{\Omega}\vert\Omega_{bc}(1S)\rangle+\cos\phi_{\Omega}\vert\Omega_{bc}^{\prime}(1S)\rangle,
\end{split}
\end{equation}
in which $\phi_{\Xi}$ and $\phi_{\Omega}$ represent corresponding mixing angle. With the spatial wave functions obtained in Sec.~\ref{sec3}, the effective mixing angles are extracted as
\begin{equation}
\begin{split}
\phi_{\Xi}=&-25.15^{\circ},\\
\phi_{\Omega}=&-25.31^{\circ},
\end{split}
\end{equation}
which are close to the values of $-23.0^{\circ}$ and $-23.5^{\circ}$, respectively, adopted in Ref.~\cite{Cheng:2026siq} by using bag model.

The resulting partial decay widths and corresponding branching fractions are summarized in Table~\ref{tab:DecayWidth}. In our predictions, several decay channels have relatively large branching fractions, namely,
\begin{equation}
\begin{split}
\mathcal{B}(\Xi_{bc}^{+}\to\Xi_{cc}^{++}\pi^{-})=&7.21\times10^{-4},\\
\mathcal{B}(\Xi_{bc}^{0}\to\Xi_{cc}^{+}\pi^{-})=&1.85\times10^{-4},\\
\mathcal{B}(\Omega_{bc}^{0}\to\Omega_{cc}^{+}\pi^{-})=&4.74\times10^{-4}.
\end{split}
\end{equation}
These large branching fractions are primarily attributed to the $T$-diagram contributions. In contrast, the branching fraction of the $\Xi_{bc}^{+}\to\Xi_{cc}^{+}\pi^{0}$ channel is considerably small, amounting to
\begin{equation}
\mathcal{B}(\Xi_{bc}^{+}\to\Xi_{cc}^{+}\pi^{0})=3.93\times10^{-7}.
\end{equation}
For comparison, we also evaluate the individual contributions of the $W$-emission and $W$-exchange diagrams to the branching fractions separately. Although the branching fractions arising solely from the $W$-exchange diagrams are very small, their interference with the $W$-emission amplitudes can nevertheless have a significant impact on the total branching fraction, as exemplified by the $\Xi_{bc}^{+}\to\Xi_{cc}^{+}\pi^{0}$ channel.

\begin{table*}[htbp]\centering
\caption{Predicted partial widths and branching fractions. The columns $\mathcal{B}_{\text{em}}$ and $\mathcal{B}_{\text{pole}}$ include only $W$-emission and $W$-exchange contributions, respectively, whereas $\Gamma$ and $\mathcal{B}$ include all contributions and their interference.}
\label{tab:DecayWidth}
\renewcommand\arraystretch{1.15}
\begin{tabular*}{150mm}{l@{\extracolsep{\fill}}cccc}
\toprule[1pt]
\toprule[0.5pt]
Channel  &$\Gamma~[\text{GeV}]$  &$\mathcal{B}_{\text{em}}$  &$\mathcal{B}_{\text{pole}}$  &$\mathcal{B}$\\
\midrule[0.5pt]
$\Xi_{bc}^{+}\to\Xi_{cc}^{++}\pi^{-}$       &$1.29\times10^{-15}$  &$7.36\times10^{-4}$  &$4.27\times10^{-7}$   &$7.21\times10^{-4}$\\
$\Xi_{bc}^{+}\to\Xi_{cc}^{+}\pi^{0}$        &$7.05\times10^{-19}$  &$7.77\times10^{-7}$  &$0.72\times10^{-7}$   &$3.93\times10^{-7}$\\
$\Xi_{bc}^{0}\to\Xi_{cc}^{+}\pi^{-}$        &$1.22\times10^{-15}$  &$1.83\times10^{-4}$  &$0.93\times10^{-7}$   &$1.85\times10^{-4}$\\
$\Omega_{bc}^{0}\to\Omega_{cc}^{+}\pi^{-}$  &$1.36\times10^{-15}$  &$4.74\times10^{-4}$  &   &$4.74\times10^{-4}$\\
$\Omega_{bc}^{0}\to\Xi_{cc}^{+}K^{-}$       &$5.38\times10^{-17}$  &$1.84\times10^{-5}$  &$3.64\times10^{-7}$   &$1.87\times10^{-5}$\\
\bottomrule[0.5pt]
\bottomrule[1pt]
\end{tabular*}
\end{table*}

The ratios of branching fractions for decay channels with the same parent baryon are independent of the parent-baryon lifetime. In our numerical results, we have
\begin{equation}
\begin{split}
R_{\Xi}\equiv&\frac{\mathcal{B}(\Xi_{bc}^{+}\to\Xi_{cc}^{+}\pi^{0})}{\mathcal{B}(\Xi_{bc}^{+}\to\Xi_{cc}^{++}\pi^{-})}=5.45\times10^{-4},\\
R_{\Omega}\equiv&\frac{\mathcal{B}(\Omega_{bc}^{0}\to\Xi_{cc}^{+}K^{-})}{\mathcal{B}(\Omega_{bc}^{0}\to\Omega_{cc}^{+}\pi^{-})}=3.95\times10^{-2},
\end{split}
\end{equation}
Keeping only the $W$-emission contributions give $R_{\Xi}=1.06\times10^{-3}$ and $R_{\Omega}=3.88\times10^{-2}$, respectively. The comparison shows that $R_{\Xi}$ is particularly sensitive to the $W$-exchange contributions, making it a potentially useful observable for probing the interference effects between $W$-emission and $W$-exchange mechanisms.

In addition, we investigate the asymmetry parameter $\alpha$, which is defined by
\begin{equation}
\alpha=\frac{2\text{Re}[(\mathcal{M}_{\text{PV}}^{-1/2,-1/2})^{*}\mathcal{M}_{\text{PC}}^{-1/2,-1/2}]}{\vert\mathcal{M}_{\text{PC}}^{-1/2,-1/2}\vert^{2}+\vert\mathcal{M}_{\text{PV}}^{-1/2,-1/2}\vert^{2}}.
\label{eq:alpha}
\end{equation}
The asymmetry parameter $\alpha$ is affected by both the relative magnitudes and the relative phase of the PC and PV amplitudes, thereby providing information complementary to the branching fraction. Our results for the asymmetry parameter $\alpha$ are summarized in Table~\ref{tab:Alpha}.

\begin{table}[htbp]\centering
\caption{Predicted decay asymmetry parameters $\alpha$, in which $\alpha_{\text{em}}$ and $\alpha$ include only $W$-emission and all contributing contributions, respectively.}
\label{tab:Alpha}
\renewcommand\arraystretch{1.15}
\begin{tabular*}{76mm}{l@{\extracolsep{\fill}}cc}
\toprule[1pt]
\toprule[0.5pt]
Channel  &$\alpha_{\text{em}}$  &$\alpha$\\
\midrule[0.5pt]
$\Xi_{bc}^{+}\to\Xi_{cc}^{++}\pi^{-}$       &$-0.52$  &$-0.48$\\
$\Xi_{bc}^{+}\to\Xi_{cc}^{+}\pi^{0}$        &$-0.89$  &$-0.97$\\
$\Xi_{bc}^{0}\to\Xi_{cc}^{+}\pi^{-}$        &$-0.49$  &$-0.45$\\
$\Omega_{bc}^{0}\to\Omega_{cc}^{+}\pi^{-}$  &$-0.52$  &$-0.52$\\
$\Omega_{bc}^{0}\to\Xi_{cc}^{+}K^{-}$       &$-0.81$  &$-0.94$\\
\bottomrule[0.5pt]
\bottomrule[1pt]
\end{tabular*}
\end{table}

\subsection{Prospects for experimental searches}
\label{sec4.3}

The experimental discovery of double-charmed baryons provides important foundations for searching our concerned nonleptonic decays of bottom-charmed baryons. The LHCb Collaboration first observed the $\Xi_{cc}^{++}$ in 2017 through its decay into $\Lambda_{c}^{+}K^{-}\pi^{+}\pi^{+}$~\cite{LHCb:2017iph}, and subsequently established additional decay modes, including $\Xi_{cc}^{++}\to\Xi_{c}^{+}\pi^{+}$~\cite{LHCb:2018pcs}, $D^{+}pK^{-}\pi^{+}$~\cite{LHCb:2019ybf}, $\Xi_{c}^{\prime+}\pi^{+}$~\cite{LHCb:2022rpd}, and $\Xi_{c}^{0}\pi^{+}\pi^{+}$~\cite{LHCb:2025shu}. More recently, the $\Xi_{cc}^{+}$ and $\Omega_{cc}^{+}$ baryons were observed by the LHCb Collaboration through the $\Lambda_{c}^{+}K^{-}\pi^{+}$~\cite{LHCb:2026pxn} and $\Omega_{c}^{0}\pi^{+}$~\cite{LHCb:2026lnj} final states, respectively.

Among the five nonleptonic decays investigated, $\Xi_{bc}^{+}\to\Xi_{cc}^{++}\pi^{-}$ has the largest predicted branching fraction. Together with the experimentally established decay modes of double-charmed baryon $\Xi_{cc}^{++}$, \textit{i.e.,} $\Xi_{cc}^{++}\to\Lambda_{c}^{+}K^{-}\pi^{+}\pi^{+}$, $\Xi_{c}^{+}\pi^{+}$, and $\Xi_{c}^{0}\pi^{+}\pi^{+}$, this decay channel provides a particularly promising opportunity for searching for the bottom-charmed baryon $\Xi_{bc}^{+}$ through the reconstructed final states $pK^{-}K^{-}\pi^{+}\pi^{+}\pi^{+}\pi^{-}$ and $pK^{-}\pi^{+}\pi^{+}\pi^{-}$, as shown in Table~\ref{tab:reconstruction}.

\begin{table*}[htbp]\centering
\caption{Possible reconstruction channels for the final-state double-charmed baryons in the nonleptonic decays of bottom-charmed baryons.}
\label{tab:reconstruction}
\renewcommand\arraystretch{1.15}
\begin{tabular*}{150mm}{l@{\extracolsep{\fill}}lll}
\toprule[1pt]
\toprule[0.5pt]
\text{Primary decay}  &\text{Double-charmed}  &\text{Subsequent charmed-}  &\text{Reconstructed final}\\
\text{channel}  &\text{baryon decay}  &\text{baryon decay}  &\text{state}\\
\midrule[0.5pt]
$\Xi_{bc}^{+}\to\Xi_{cc}^{++}\pi^{-}$  &$\Xi_{cc}^{++}\to\Lambda_{c}^{+}K^{-}\pi^{+}\pi^{+}$  &$\Lambda_{c}^{+}\to{pK^{-}\pi^{+}}$  &$pK^{-}K^{-}\pi^{+}\pi^{+}\pi^{+}\pi^{-}$\\
$\Xi_{bc}^{+}\to\Xi_{cc}^{++}\pi^{-}$  &$\Xi_{cc}^{++}\to\Xi_{c}^{+}\pi^{+}$  &$\Xi_{c}^{+}\to{pK^{-}\pi^{+}}$  &$pK^{-}\pi^{+}\pi^{+}\pi^{-}$\\
$\Xi_{bc}^{+}\to\Xi_{cc}^{++}\pi^{-}$  &$\Xi_{cc}^{++}\to\Xi_{c}^{0}\pi^{+}\pi^{+}$  &$\Xi_{c}^{0}\to{pK^{-}K^{-}\pi^{+}}$  &$pK^{-}K^{-}\pi^{+}\pi^{+}\pi^{+}\pi^{-}$\\
$\Xi_{bc}^{+}\to\Xi_{cc}^{+}\pi^{0}$  &$\Xi_{cc}^{+}\to\Lambda_{c}^{+}K^{-}\pi^{+}$  &$\Lambda_{c}^{+}\to{pK^{-}\pi^{+}}$  &$pK^{-}K^{-}\pi^{+}\pi^{+}\pi^{0}$\\
$\Xi_{bc}^{0}\to\Xi_{cc}^{+}\pi^{-}$  &$\Xi_{cc}^{+}\to\Lambda_{c}^{+}K^{-}\pi^{+}$  &$\Lambda_{c}^{+}\to{pK^{-}\pi^{+}}$  &$pK^{-}K^{-}\pi^{+}\pi^{+}\pi^{-}$\\
$\Omega_{bc}^{0}\to\Omega_{cc}^{+}\pi^{-}$  &$\Omega_{cc}^{+}\to\Omega_{c}^{0}\pi^{+}$  &$\Omega_{c}^{0}\to{pK^{-}K^{-}\pi^{+}}$  &$pK^{-}K^{-}\pi^{+}\pi^{+}\pi^{-}$\\
$\Omega_{bc}^{0}\to\Xi_{cc}^{+}K^{-}$  &$\Xi_{cc}^{+}\to\Lambda_{c}^{+}K^{-}\pi^{+}$  &$\Lambda_{c}^{+}\to{pK^{-}\pi^{+}}$  &$pK^{-}K^{-}K^{-}\pi^{+}\pi^{+}$\\
\bottomrule[0.5pt]
\bottomrule[1pt]
\end{tabular*}
\end{table*}

Besides, the decays $\Xi_{bc}^{0}\to\Xi_{cc}^{+}\pi^{-}$ and $\Omega_{bc}^{0}\to\Omega_{cc}^{+}\pi^{-}$, with predicted branching fractions of $1.85\times10^{-4}$ and $4.74\times10^{-4}$, respectively, are also potentially accessible, with the reconstruction chains $\Xi_{cc}^{+}\to\Lambda_{c}^{+}K^{-}\pi^{+}$, followed by $\Lambda_{c}^{+}\to{pK^{-}\pi^{+}}$, and $\Omega_{cc}^{+}\to\Omega_{c}^{0}\pi^{+}$, followed by $\Omega_{c}^{0}\to{pK^{-}K^{-}\pi^{+}}$.

\section{Conclusion}
\label{sec5}

In this work, we investigate five two-body nonleptonic decays of bottom-charmed baryons into double-charmed baryons, namely $\Xi_{bc}^{+}\to\Xi_{cc}^{++}\pi^{-}$, $\Xi_{bc}^{+}\to\Xi_{cc}^{+}\pi^{0}$, $\Xi_{bc}^{0}\to\Xi_{cc}^{+}\pi^{-}$, $\Omega_{bc}^{0}\to\Omega_{cc}^{+}\pi^{-}$, and $\Omega_{bc}^{0}\to\Xi_{cc}^{+}K^{-}$, induced by the tree-level $b\to{c\bar{u}d}$ weak transition. The relevant decay amplitudes are calculated within the framework of the nonrelativistic quark model, with the baryon spatial wave functions determined dynamically by numerically solving the three-body Schr\"{o}dinger equations with a nonrelativistic quark potential model. In particular, the $W$-exchange amplitudes are evaluated using the pole model, with the contributions from the intermediate states $\Xi_{cc}^{+}(1S,2S,1P)$ and $\Xi_{bc}^{+}(1S,2S,1P)$ included.

Our numerical results show that the decay channels $\Xi_{bc}^{+}\to\Xi_{cc}^{++}\pi^{-}$, $\Xi_{bc}^{0}\to\Xi_{cc}^{+}\pi^{-}$, and $\Omega_{bc}^{0}\to\Omega_{cc}^{+}\pi^{-}$, are dominated by the $T$ diagrams, with the corresponding branching fractions of $7.21\times10^{-4}$, $1.85\times10^{-4}$, and $4.74\times10^{-4}$, respectively. These large branching fractions make the three channels promising candidates for searches at LHCb experiment. The $W$-exchange amplitudes are much smaller than those contributed by the $T$ diagrams, but are comparable in magnitude to the $C^{\prime}$ amplitudes. Consequently, the interference effects between the $W$-emission and $W$-exchange amplitudes can significantly impact the total branching fractions, particularly for the channel $\Xi_{bc}^{+}\to\Xi_{cc}^{+}\pi^{0}$.

We further investigate the ratios of branching fractions for decay channels with the same parent bottom-charmed baryon. The ratio $R_{\Xi}\equiv\mathcal{B}(\Xi_{bc}^{+}\to\Xi_{cc}^{+}\pi^{0})/\mathcal{B}(\Xi_{bc}^{+}\to\Xi_{cc}^{++}\pi^{-})$ is found to be sensitive to the $W$-exchange contributions, \textit{i.e.,} $R_{\Xi}=5.45\times10^{-4}$ by considering all contributions, while $R_{\Xi}=1.06\times10^{-3}$ by keeping only $W$-emission contributions. This difference highlights the importance of accounting for the interference effects between $W$-emission and $W$-exchange amplitudes, suggesting that the ratio $R_{\Xi}$ can serve as a useful observable for probing the interplay between these two decay mechanisms.

Finally, in view of the experimentally observed decay modes of the double-charmed baryons, we discuss possible decay chains for reconstructing the bottom-charmed baryon nonleptonic decays considered in this work. Our predictions provide useful guidance for future experimental searches for bottom-charmed baryons and may contribute to improving our understanding of their nonleptonic decay dynamics.

\section*{ACKNOWLEDGMENTS}

This work is supported by the National Natural Science Foundation of China under Grant No. 12447155, and the Fundamental Research Funds for the Central Universities under Grant No. 26CX06073A.

\appendix

\section{Spin-flavor matrix elements for $W$-emission processes}
\label{app01}

\setcounter{equation}{0}
\renewcommand{\theequation}{A.\arabic{equation}}

\setcounter{table}{0}
\renewcommand{\thetable}{A\Roman{table}}

In this appendix, we present the spin-flavor matrix elements for the $W$-emission processes. We first specify the spin-flavor wave functions of the relevant $S$-wave bottom-charmed baryons and double-charmed baryons, as well as the spin wave function of the pseudoscalar mesons.

The $S$-wave double-charmed baryons $\Xi_{cc}^{++}$, $\Xi_{cc}^{+}$ and $\Omega_{cc}^{+}$ form an SU(3) flavor triplet. Their spin-flavor wave functions are given by~\cite{Perez-Marcial:1989sch,Li:2025noz,Li:2026kxp}
\begin{equation}
\vert\mathcal{B}_{cc}\rangle=-\frac{1}{\sqrt{3}}\big{[}ccq\chi_{S}+(13)+(23)\big{]},\\
\end{equation}
where $q=\{u,d,s\}$. The spin-flavor wave functions of the $S$-wave bottom-charmed baryons are written as
\begin{equation}
\begin{split}
\vert\mathcal{B}_{bc}\rangle=&\frac{1}{\sqrt{6}}\big{[}(bcq-cbq)\chi_{A}+(13)+(23)\big{]},\\
\vert\mathcal{B}_{bc}^{\prime}\rangle=&\frac{1}{\sqrt{6}}\big{[}(bcq+cbq)\chi_{S}+(13)+(23)\big{]}.
\end{split}
\end{equation}
Here, we have
\begin{equation}
\begin{split}
abc\chi_{S}^{-1/2}=&\frac{1}{\sqrt{6}}(-2a^{\downarrow}b^{\downarrow}c^{\uparrow}+a^{\uparrow}b^{\downarrow}c^{\downarrow}+a^{\downarrow}b^{\uparrow}c^{\downarrow}),\\
abc\chi_{A}^{-1/2}=&\frac{1}{\sqrt{2}}(a^{\uparrow}b^{\downarrow}c^{\downarrow}-a^{\downarrow}b^{\uparrow}c^{\downarrow}),\\
abc\chi_{S}^{+1/2}=&\frac{1}{\sqrt{6}}(2a^{\uparrow}b^{\uparrow}c^{\downarrow}-a^{\uparrow}b^{\downarrow}c^{\uparrow}-a^{\downarrow}b^{\uparrow}c^{\uparrow}),\\
abc\chi_{A}^{+1/2}=&\frac{1}{\sqrt{2}}(a^{\uparrow}b^{\downarrow}c^{\uparrow}-a^{\downarrow}b^{\uparrow}c^{\uparrow}).
\end{split}
\end{equation}

The spin wave function of pseudoscalar meson is adopted as
\begin{equation}
\chi_{P}=\frac{1}{\sqrt{2}}(\uparrow\bar{\downarrow}-\downarrow\bar{\uparrow}).
\end{equation}
In evaluating the spin matrix elements, we employ the particle-hole conjugation convention, \textit{i.e.,}
\begin{equation}
\langle{j,-m}\vert\to{(-1)^{j+m}}\vert{j,m}\rangle.
\end{equation}
This relation makes the antiquark spin transform as $\langle\bar{\uparrow}\vert{\to}\vert{\downarrow}\rangle$ and $\langle\bar{\downarrow}\vert\to -\vert{\uparrow}\rangle$.

Using the above spin-flavor conventions, we evaluate the spin-flavor matrix elements for the $W$-emission processes. The corresponding values of $\langle{\mathcal{B}_{f}}{\downarrow}\vert\hat{\mathcal{O}}\vert{\mathcal{B}_{i}}{\downarrow}\rangle$ are summarized in Tables~\ref{tab:Tfactor} and \ref{tab:Cprimfactor} for the $T$ and $C^{\prime}$ diagrams, respectively. Besides, the corresponding spin-up matrix elements $\langle{\mathcal{B}_{f}}{\uparrow}\vert\hat{\mathcal{O}}\vert{\mathcal{B}_{i}}{\uparrow}\rangle$ can be obtained by relating to the spin-down ones, \textit{i.e.,}
\begin{equation}
\begin{split}
\langle{\mathcal{B}_{f}}{\uparrow}\vert\hat{\mathcal{O}}\vert{\mathcal{B}_{i}}{\uparrow}\rangle
=\left\{
\begin{array}{ll}
-\langle{\mathcal{B}_{f}}{\downarrow}\vert\hat{\mathcal{O}}\vert{\mathcal{B}_{i}}{\downarrow}\rangle, &\text{for PC amplitudes},\\
+\langle{\mathcal{B}_{f}}{\downarrow}\vert\hat{\mathcal{O}}\vert{\mathcal{B}_{i}}{\downarrow}\rangle, &\text{for PV amplitudes}.\\
\end{array}
\right.
\label{eq:relation11}
\end{split}
\end{equation}
In addition, the spin-flip matrix elements vanish,
\begin{equation}
\langle{\mathcal{B}_{f}}{\uparrow}\vert\hat{\mathcal{O}}\vert{\mathcal{B}_{i}}{\downarrow}\rangle=\langle{\mathcal{B}_{f}}{\downarrow}\vert\hat{\mathcal{O}}\vert{\mathcal{B}_{i}}{\uparrow}\rangle=0.
\end{equation}
It should be noted that the symbols $\downarrow$ and $\uparrow$ denote spin projections $S_{z}=-1/2$ and $S_{z}=+1/2$, respectively.

\section{Spin-flavor matrix elements for $W$-exchange processes}
\label{app02}

\setcounter{equation}{0}
\renewcommand{\theequation}{B.\arabic{equation}}

\setcounter{table}{0}
\renewcommand{\thetable}{B\Roman{table}}

In this appendix, we present the spin-flavor matrix elements for the $W$-exchange processes. Their evaluation requires the spin-flavor wave functions for both the $S$-wave and $P$-wave baryons with $J^{P}=1/2^{+}$ and $J^{P}=1/2^{-}$, respectively. The spin-flavor wave functions of the $S$-wave baryons are given in Appendix~\ref{app01}, while those of the $P$-wave excitations are discussed below.

For the $P$-wave excitations, the total orbital angular momentum $L=1$ is coupled to the total quark spin $S=1/2$ or $3/2$ to form $J=1/2$. The corresponding spatial-spin-flavor wave functions can be expressed as
\begin{equation}
\Psi^{J,J_{z}}_{{}^{2S+1}\zeta}=\sum_{L_{z},S_{z}}\langle{L,L_{z};S,S_{z}}\vert{J,J_{z}}\rangle
\psi_{L,L_{z}}^{\zeta}\chi_{{}^{2S+1}\zeta}^{S_{z}},
\end{equation}
where $\zeta=\rho$ or $\lambda$ denotes the excitation mode, and $\psi$ and $\chi$ represent the spatial and spin-flavor wave functions, respectively. In the following, we suppress the spin projection $S_{z}$ in the spin-flavor wave functions for brevity.

For the $\lambda$-mode excitations with total quark spin $S=1/2$, the spin-flavor wave functions are identical to those of the corresponding $S$-wave states, \textit{i.e.,}
\begin{equation}
\begin{split}
\vert\mathcal{B}_{cc}\rangle_{{}^{2}\lambda}=&-\frac{1}{\sqrt{3}}\big{[}ccq\chi_{S}+(13)+(23)\big{]},\\
\vert\mathcal{B}_{bc}\rangle_{{}^{2}\lambda}=&\frac{1}{\sqrt{6}}\big{[}(bcq-cbq)\chi_{A}+(13)+(23)\big{]},\\
\vert\mathcal{B}_{bc}^{\prime}\rangle_{{}^{2}\lambda}=&\frac{1}{\sqrt{6}}\big{[}(bcq+cbq)\chi_{S}+(13)+(23)\big{]}.
\end{split}
\end{equation}
while for the $\lambda$-mode excitations with $S=3/2$, we adopt the following forms~\cite{Li:2025noz,Li:2026kxp}
\begin{equation}
\begin{split}
\vert\mathcal{B}_{cc}\rangle_{{}^{4}\lambda}=&-\frac{1}{\sqrt{3}}\big{[}ccq\chi_{s}+(13)+(23)\big{]},\\
\vert\mathcal{B}_{bc}^{\prime}\rangle_{{}^{4}\lambda}=&\frac{1}{\sqrt{6}}\big{[}(bcq+cbq)\chi_{s}+(13)+(23)\big{]},
\end{split}
\end{equation}
where $\chi_{s}$ denotes the totally symmetric spin wave function. Its four spin components corresponding to $S_{z}=\pm1/2$ and $\pm3/2$ are explicitly given by
\begin{equation}
\begin{split}
abc\chi_{s}^{-3/2}=&a^{\downarrow}b^{\downarrow}c^{\downarrow},\\
abc\chi_{s}^{-1/2}=&\frac{1}{\sqrt{3}}(a^{\downarrow}b^{\downarrow}c^{\uparrow}+a^{\uparrow}b^{\downarrow}c^{\downarrow}+a^{\downarrow}b^{\uparrow}c^{\downarrow}),\\
abc\chi_{s}^{+1/2}=&\frac{1}{\sqrt{3}}(a^{\downarrow}b^{\uparrow}c^{\uparrow}+a^{\uparrow}b^{\uparrow}c^{\downarrow}+a^{\uparrow}b^{\downarrow}c^{\uparrow}),\\
abc\chi_{s}^{+3/2}=&a^{\uparrow}b^{\uparrow}c^{\uparrow}.
\end{split}
\end{equation}

Similarly, the spin-flavor wave functions of the $\rho$-mode excited baryons with $S=1/2$ read~\cite{Li:2025noz,Li:2026kxp}
\begin{equation}
\begin{split}
\vert\mathcal{B}_{cc}\rangle_{{}^{2}\rho}=&-\frac{1}{\sqrt{3}}\big{[}ccq\chi_{A}+(13)+(23)\big{]},\\
\vert\mathcal{B}_{bc}\rangle_{{}^{2}\rho}=&\frac{1}{\sqrt{6}}\big{[}(bcq-cbq)\chi_{S}+(13)+(23)\big{]},\\
\vert\mathcal{B}_{bc}^{\prime}\rangle_{{}^{2}\rho}=&\frac{1}{\sqrt{6}}\big{[}(bcq+cbq)\chi_{A}+(13)+(23)\big{]},
\end{split}
\end{equation}
while for the $\rho$-mode excitations with $S=3/2$, we adopt
\begin{equation}
\begin{split}
\vert\mathcal{B}_{bc}\rangle_{{}^{4}\rho}=\frac{1}{\sqrt{6}}\big{[}(bcq-cbq)\chi_{s}+(13)+(23)\big{]}.
\end{split}
\end{equation}

Using the spin-flavor conventions specified above, we evaluate the spin-flavor matrix elements associated with the weak vertices of the $W$-exchange processes. Our results for the PC and PV amplitudes are summarized in Tables~\ref{tab:polefactorPC} and \ref{tab:polefactorPV}, respectively. 

In addition, our results of the spin-flavor matrix elements $\langle{\mathcal{B}^{\prime}{\downarrow}}\vert\hat{I}_{P}\sigma_{z}\vert{\mathcal{B}{\downarrow}}\rangle$ associated with the baryon-pseudoscalar meson vertices are summarized in Table~\ref{tab:gA}. The corresponding spin-up matrix elements can be evaluated analogously, while the spin-flip matrix elements vanish,
\begin{equation}
\langle{\mathcal{B}^{\prime}{\uparrow}}\vert\hat{I}_{P}\sigma_{z}\vert{\mathcal{B}{\downarrow}}\rangle=\langle{\mathcal{B}^{\prime}{\downarrow}}\vert\hat{I}_{P}\sigma_{z}\vert{\mathcal{B}{\uparrow}}\rangle=0.
\end{equation}

\end{document}